\documentclass[11pt,a4paper]{amsart}
\usepackage{amsmath,amssymb,amsthm,mathtools}
\usepackage[margin=2.7cm]{geometry}
\usepackage{enumitem}
\usepackage{xcolor}
\usepackage[colorlinks=true,linkcolor=blue!60!black,citecolor=blue!60!black]{hyperref}

\newtheorem{theorem}{Theorem}[section]
\newtheorem{proposition}[theorem]{Proposition}
\newtheorem{lemma}[theorem]{Lemma}
\newtheorem{corollary}[theorem]{Corollary}
\theoremstyle{definition}

\theoremstyle{remark}
\newtheorem{remark}[theorem]{Remark}
\newtheorem{example}[theorem]{Example}

\newcommand{\R}{\mathbb{R}}
\newcommand{\Z}{\mathbb{Z}}
\newcommand{\N}{\mathbb{N}}
\newcommand{\C}{\mathbb{C}}
\newcommand{\Hil}{\mathcal{H}}
\newcommand{\Q}{\mathcal{Q}}
\newcommand{\hb}{\hbar}
\newcommand{\ip}[2]{\langle #1,#2\rangle}
\newcommand{\norm}[1]{\lVert #1\rVert}
\newcommand{\abs}[1]{\lvert #1\rvert}
\newcommand{\dd}{\,\mathrm{d}}
\newcommand{\eph}{e_{\varphi}}
\newcommand{\affil}[1]{\dedicatory{\upshape #1}}

\makeatletter
\renewcommand\section{\@startsection{section}{1}%
  \z@{.7\linespacing\@plus\linespacing}{.5\linespacing}%
  {\normalfont\bfseries\centering}}
\renewcommand\subsection{\@startsection{subsection}{2}%
  \z@{.7\linespacing\@plus\linespacing}{.5\linespacing}%
  {\normalfont\bfseries}}
\makeatother

\title{The classical limit of the ``tower of states'' for the Mexican hat potential}
\author{Christiaan J.F. van de Ven}
\affil{Radboud University, Faculty of Science, Heyendaalseweg 135,\\
6525 AJ Nijmegen, The Netherlands\\
\href{mailto:chris.vandeven@ru.nl}{\texttt{chris.vandeven@ru.nl}}}
\date{\today}

\begin{document}
\maketitle

\begin{abstract}
We consider the two-dimensional Schr\"{o}dinger operator $h_\hb=-\frac{\hb^2}{2m}\Delta+\frac{\lambda}{4}(|x|^2-a^2)^2$ with the $SO(2)$-symmetric Mexican hat
potential, and Anderson's  ``tower of states'', i.e.  the lowest eigenvectors $(\psi^{(n)}_\hb)_{n\in\Z}$ in the angular-momentum sectors. For the  superpositions
$\psi^{(N,\theta)}_\hb:=(2N+1)^{-1/2}\sum_{|n|\le N}e^{in\theta}\psi^{(n)}_\hb$
we determine the behaviour of the associated Husimi measures $\mu_{\psi}$ on phase space $\R^4$ in all orders of the limits $\hb\to0$ and $N\to\infty$. More specifically, we prove: (i) at fixed $\hb$, $\mu_{\psi^{(N,\theta)}_\hb}\to0$ vaguely as $N\to\infty$, so the iterated limit $\lim_{\hb\to0}\lim_{N\to\infty}$ is the zero measure; (ii) at fixed $N$, $\mu_{\psi^{(N,\theta)}_\hb}$ converges as $\hb\to0$ to a Fej\'{e}r-kernel distribution on the circle of classical minima, and consequently $\lim_{N\to\infty}\lim_{\hb\to0}\mu_{\psi^{(N,\theta)}_\hb}$ is the Dirac measure at $(p,q)=(0,a(\cos\theta,-\sin\theta))$; (iii) the Dirac limit also holds along any joint limit with $N\to\infty$ and $\hb N^2\to0$, and more generally for weighted superpositions of those states satisfying an explicit criterion. Together, these results give a rigorous semiclassical description of spontaneous symmetry breaking via the tower of states: suitable
superpositions of tower states localise at a single classical ground state if the number of angular-momentum sectors $N$ grows slowly compared to $\hb^{-1/2}$, whereas at fixed $\hb$ they escape to infinity as $N\to\infty$. 
\end{abstract}
\maketitle
\tableofcontents

\section{Introduction}
Spontaneous symmetry breaking (SSB) poses a well-known puzzle for quantum theory. A classical system usually  has a whole family of ground states, which are mapped into each other by the pertinent symmetry group but are not individually invariant, and in nature typically only one of them is realised, i.e. the system is in a pure, non-invariant state. In contrast, a quantum system with finitely many degrees of freedom,  in most cases comes with a unique ground state, which is therefore invariant under every symmetry the Hamiltonian may have. Hence SSB cannot be seen in the ground state of a finite quantum system, and from a mathematical perspective it can only emerge in a limit: as the number $V$ of lattice sites goes to infinity in quantum statistical mechanics, or, in the classical limit, as a scaled version of Planck's constant $\hb$ goes to zero \cite{Landsman,vandeVen2022}.
 On the other hand, decades of experimental evidence show that emergent phenomena such as SSB and phase transitions occur in real materials, and hence in finite
systems, even though in theory they seem forbidden there, owing to the uniqueness of the relevant ground or equilibrium states.  This is the first problem. The idealised limits $V=\infty$ and $\hb=0$ can therefore not be what is ``physically real''. Instead,
following Butterfield \cite{Butterfield2011}, the physically relevant behaviour is a weaker but robust version of the limiting phenomenon that already occurs for large but finite $V$, respectively small but positive $\hb$
\cite{vandeVen2023}.

A second problem is that even the limit does not give the state seen in nature.
In either limit, $V\to\infty$ or $\hb\to 0$,  the pure, invariant ground state typically converges, in
the sense of the associated probability measures on phase space, to the symmetric
mixture of all classical ground states \cite{LMvdV,MvdV}. This already signals SSB, since
the limit state is invariant but no longer pure \cite[Chapter 10]{Landsman}, but it is a mixture rather than a single pure,
non-invariant state. As a result, for large but
finite $V$ or small but positive $\hb$ the ground state, although pure, 
does not select any particular classical ground state, in
contrast to what is observed in nature. One then needs a mechanism that
produces, at large but finite $V$ or small but positive $\hb$, states whose limit
is a \emph{single} symmetry-broken ground state of the limiting system, rather
than this symmetric mixture. Two such mechanisms are known in this context:
Anderson's tower of states and the so-called ``flea mechanism'', see below.

The first mechanism goes back to Anderson \cite{Anderson1952}. In a finite
lattice system with continuous symmetry and long-range order, such as an
antiferromagnet, the unique, symmetric ground state is accompanied by a
\emph{tower} of low-lying states in different symmetry sectors, whose excitation
energies vanish as the volume $V$ grows.  Since these states lie in different
symmetry sectors, suitable superpositions of them are no longer invariant. This
addresses both problems outlined above: already for large but finite $V$, these
superpositions are pure, non-invariant states, with energy close to
that of the ground state, and in a suitable limit they are expected to converge to a single
symmetry-broken ground state rather than to the symmetric mixture.
Koma and Tasaki \cite{KomaTasaki1994} proved that these excitation energies are at most of
order $M^2/V$ in the sector of charge $M$, for $|M|\le C\sqrt V$, assuming a
$U(1)\times\Z_2$ symmetry, whereas Tasaki \cite{Tasaki2019} extended this to models with
only $U(1)$ symmetry, among other things. The latter has led  to a nearly
complete picture of the relation between long-range order and SSB in
such lattice systems. The superpositions are, however, not ground states themselves, and they involve an
additional parameter, the number of superposed tower states.

The second mechanism was discovered by Jona-Lasinio, Martinelli and Scoppola
\cite{JonaLasinio1981} for the Schr\"odinger operator with a symmetric double well potential, rigorously formalised and
named \emph{flea on the elephant} by Simon \cite{Simon1985}, and interpreted in
the context of SSB in \cite{LandsmanReuvers,vandeVen2023,vdVGRL}. The two lowest
eigenvalues of the double well are separated by an exponentially small tunnelling
splitting $\sim e^{-d/\hb}$. As demonstrated in \cite{Simon1985}, even a tiny asymmetric perturbation of the
potential, whose support is disjoint from both wells (the ``flea''), can dominate this splitting if it is suitably located,
and the ground state of the perturbed operator
then localises in a single well as $\hb\to0$.  This also addresses both problems: already for small but positive $\hb$ the
perturbed ground state is essentially localised in one well, and as $\hb\to0$ it
converges to a single classical ground state rather than to the symmetric
mixture. Moreover, the flea avoids the artificial choice of superposition and
the additional limit required by Anderson's approach: it naturally generates a
symmetry-breaking superposition of low-lying states as the ground state of the
perturbed operator. The mechanism has been developed further in connection
with the measurement problem \cite{LandsmanReuvers} and transferred to mean-field
spin systems \cite{vdVGRL}. 
\\\\
\noindent
In this paper we study these two problems in the simplest model with a
continuous symmetry, the two-dimensional ``Mexican hat'', which is the
rotationally symmetric analogue of the one-dimensional double well (see \cite{LandsmanReuvers,Simon1985} for details hereon):
\begin{align}\label{our model}
h_\hb=-\frac{\hb^2}{2m}\Delta+\frac\lambda4\big(|x|^2-a^2\big)^2
\quad\text{on }L^2(\R^2).
\end{align}
Its classical ground states are the points
$(p,q)=(0,q)$ with $|q|=a$, which form a circle, whereas its quantum ground state
$\psi^{(0)}_\hb$ is unique and rotation invariant. As $\hb\to0$, the Husimi
measure of $\psi^{(0)}_\hb$ converges to the uniform probability measure on the
circle \cite{MvdV}, a \emph{mixture} of all classical ground states, not one of them. 

To obtain a single classical ground state instead, we mainly follow Anderson's
approach. The Mexican hat model \eqref{our model} has an analogous structure to that in \cite{Tasaki2019}, with $\hb$ in
the role of the inverse volume, when $h_\hb$ is compared with the energy per site
 (see Remark \ref{rmk:tasaki}). In the sector $\Hil_n$ of angular momentum
$\hb n$, the lowest eigenvalue satisfies $E_n-E_0=O(\hb^2n^2)$, whereas all other
excitations cost energy at least of order $\hb$ (see \S\ref{sec:physint-rotor}). The lowest eigenvectors
$\psi^{(n)}_\hb\in\Hil_n$ form the tower above $E_0$.  With a natural choice of phases, $\psi^{(n)}_\hb$ is close to
$e^{in\varphi}\psi^{(0)}_\hb$ as long as $\hb n^2\to0$ (Lemma \ref{lem:overlap}):
multiplying the ground state by $e^{in\varphi}$ raises its angular momentum by
$\hb n$, just as Tasaki obtains his tower states by applying powers of an order
operator to the ground state.

For the Mexican hat, this approach had already been briefly outlined in \cite[\S3.1]{vandeVen2023} and \cite[\S10.9]{Landsman} in terms of the superposition states
$$
\psi^{(N,\theta)}_\hb=(2N+1)^{-1/2}\sum_{|n|\le N}e^{in\theta}\psi^{(n)}_\hb,
$$
but no rigorous analysis of the pertinent limits was provided.
One of our results is that the limit $N\to\infty$ cannot be taken first: at fixed
$\hb$ the Husimi measures of $\psi^{(N,\theta)}_\hb$ converge vaguely to $0$ as
$N\to\infty$, since the high-lying tower states carry the mass to infinity.
Localisation at a single classical ground state does occur in the opposite order, and also jointly, provided $N$ tends to infinity more slowly than $\hb^{-1/2}$.

More precisely, we determine the limits of the Husimi measures
$\mu_{\psi^{(N,\theta)}_\hb}$ on phase space $\R^4$ in all orders:
\begin{itemize}
\item at fixed $\hb$, the states lose all their mass in every bounded region of
phase space as $N\to\infty$ (Theorem \ref{thm:A}), so
$\lim_{\hb\to0}\lim_{N\to\infty}\mu_{\psi^{(N,\theta)}_\hb}=0$;
\item at fixed $N$, the limit $\hb\to0$ is a Fej\'er-kernel distribution on the
circle of classical minima, which concentrates at the single classical ground
state $z_\theta=(0,a(\cos\theta,-\sin\theta))$ as $N\to\infty$
(Theorem \ref{thm:B}), so
$\lim_{N\to\infty}\lim_{\hb\to0}\mu_{\psi^{(N,\theta)}_\hb}=\delta_{z_\theta}$;
\item jointly, $\mu_{\psi^{(N,\theta)}_\hb}\to\delta_{z_\theta}$ whenever
$N\to\infty$ and $\hb N^2\to0$. More generally, Theorem \ref{thm:C} gives an
explicit criterion on the weights of a superposition under which it converges to
$\delta_{z_\theta}$.
\end{itemize}
Thus the tower of states does realise SSB in the classical limit, and the limits
$\hb\to0$ and $N\to\infty$ do not commute.

The contrast with the double well is instructive. There the symmetry group
$\Z_2$ is finite and the tower consists of only two states, the even ground state
$\psi_{\hb,\rm e}$ and the odd first excited state $\psi_{\hb,\rm o}$. With a
suitable choice of sign, the superpositions
$(\psi_{\hb,\rm e}\pm\psi_{\hb,\rm o})/\sqrt2$ already localise at one of the two
classical ground states as $\hb\to0$, so no second limit $N\to\infty$ is needed
(Remark \ref{rem:doublewell}).

To a lesser extent we also study the flea mechanism. For continuous
symmetries it is unclear what a flea should look like, and attempts for the
Mexican hat have so far not produced a localised ground state
\cite[\S4]{vandeVen2023}. In Theorem~\ref{phys:thm:flea} we determine which fleas
localise the ground state.
\\\\
\noindent
In the sequel we introduce the mathematical setting,  specify the conditions and notations used throughout this paper, introduce the tower of states and the notion of classical limit, and we state our main results in the form of three theorems, \textit{cf.} Theorems \ref{thm:A}--\ref{thm:C}. We also comment on the physical interpretation and on  the flea mechanism.

\subsection{The Schr\"odinger operator with $SO(2)$ symmetry}\label{sec:setting}
\noindent
Fix $\lambda,a>0$ and let $V(x)=\frac{\lambda}{4}(|x|^2-a^2)^2$ on $\R^2$ be the ``Mexican hat''
potential. We write $x=r\eph$ in polar coordinates, with $r=|x|>0$, $\varphi\in[0,2\pi)$
and $\eph=(\cos\varphi,\sin\varphi)$. Moreover, the Hilbert space is $\Hil=L^2(\R^2)$.  For $m>0$ fixed and $\hb\in(0,1]$ we consider the sesquilinear form
\begin{equation}\label{eq:form}
  q_\hb(\phi,\psi)
  = \frac{\hb^2}{2m}\int_{\mathbb{R}^2} \overline{\nabla\phi}\cdot\nabla\psi \mathrm{d}x
  + \int_{\mathbb{R}^2} V\bar{\phi}\psi \mathrm{d}x,
  \qquad \phi,\psi\in C_c^\infty(\mathbb{R}^2),
\end{equation}
which is antilinear in the first argument and we write
\begin{equation}\label{eq:quadform}
  q_\hb(\psi) := q_\hb(\psi,\psi)
  = \frac{\hb^2}{2m}\|\nabla\psi\|^2 + \int_{\mathbb{R}^2} V|\psi|^2\mathrm{d}x,
  \qquad \psi\in C_c^\infty(\mathbb{R}^2),
\end{equation}
for the associated quadratic form. Here, $\|\cdot\|$ denotes the norm of $\mathcal{H}$, and for
$F\colon\mathbb{R}^2\to\mathbb{C}^2$ we also write (with the same symbol) $\|F\|^2=\int|F|^2\mathrm{d}x$, with $|\cdot|$ the
Euclidean norm on $\mathbb{C}^2$.

Since $q_\hb$ is  the form of the nonnegative
symmetric operator $-\frac{\hb^2}{2m}\Delta+V$ on $C_c^\infty(\R^2)$, it is closable. For convenience we denote
its closure again by $q_\hb$ and its form domain by $\Q$. Explicitly, $\Q$
consists of all $\psi\in L^2(\R^2)$ for which there exist
$\psi_k\in C_c^\infty(\R^2)$ with $\psi_k\to\psi$ in $L^2$ and $(\psi_k)$ Cauchy
with respect to the form norm
$$
  \norm{\phi}_q^2 := \norm{\phi}^2 + q_\hb(\phi),
$$
and for $\phi,\psi\in\Q$ with such sequences $(\phi_k)$ and $(\psi_k)$ one sets
$$
q_\hb(\phi,\psi):=\lim_k q_\hb(\phi_k,\psi_k),\qquad  q_\hb(\psi):=q_\hb(\psi,\psi)=\lim_k q_\hb(\psi_k).
$$
Both limits exist and are independent of the chosen sequences by closability. Since convergence in $\norm{\cdot}_q$ implies convergence of $\nabla\psi_k$
and $\sqrt V\psi_k$ in $L^2$, we have $\Q\subset H^1(\R^2)$, and
\eqref{eq:form} and \eqref{eq:quadform} remain valid on $\Q$.

We equip $\Q$ with the norm $\norm{\cdot}_q$ and
denote by $h_\hb$ the associated self-adjoint operator on $\Hil$, i.e. the unique self-adjoint operator with
$D(h_\hb)\subset\Q$ and $q_\hb(\phi,\psi)=\ip{\phi}{h_\hb\psi}$ for $\phi\in\Q$,
$\psi\in D(h_\hb)$ \cite[Thms. VI.2.1 and VI.2.6]{Kato}.  By the second representation theorem \cite[Thm. VI.2.23]{Kato}, 
$$
\Q=D(h_\hb^{1/2}) \quad\text{and}\quad q_\hb(\phi,\psi)=\ip{h_\hb^{1/2}\phi}{h_\hb^{1/2}\psi},
$$ 
for all $\phi,\psi\in\Q$. Hence, for $\psi\in\Q$,
$$
\norm{\psi}_q^2=\norm{\psi}^2+\norm{h_\hb^{1/2}\psi}^2=\norm{(h_\hb+1)^{1/2}\psi}^2,
$$
 by the spectral theorem.

We remind the reader that a subspace
$\mathcal C\subset\Q$ is called a \emph{form core} if it is dense in $\Q$ with
respect to $\norm{\cdot}_q$. Notice that by construction, $C_c^\infty(\R^2)$ is a form
core.   

Finally, for $\hb\in(0,1]$ and $\psi\in C_c^\infty(\R^2)$ we have
$\hb^2\norm{\psi}_{q,1}^2\le\norm{\psi}_q^2\le\norm{\psi}_{q,1}^2$, where
$\norm{\cdot}_{q,1}$ denotes the form norm for $\hb=1$. Hence the same
sequences are Cauchy for all $\hb$, so $\Q$ and its form cores do not depend
on $\hb$.

Since $V\ge0$ is continuous and $V(x)\to\infty$ as $|x|\to\infty$, $h_\hb\ge0$ has compact resolvent \cite[Thm. XIII.67]{RSIV}, hence purely discrete spectrum.

\subsection{Rotation symmetry and the tower of states}
\noindent
For $\alpha\in\mathbb{R}$, the rotations $(U_\alpha\psi)(x)=\psi(R_{-\alpha}x)$ commute with $h_\hb$. For $n\in\Z$ let
$$
  \Hil_n=\{\psi\in\Hil:\ \psi(r\eph)=R(r)e^{in\varphi}\ \text{for some } R:(0,\infty)\to\C \},\qquad P_n=\frac1{2\pi}\int_0^{2\pi}e^{in\alpha}U_\alpha\dd\alpha ,
$$
so that $P_n$ is the orthogonal projection onto $\Hil_n$, $\Hil=\bigoplus_{n\in\Z}\Hil_n$, and hence by rotation symmetry $h_\hb$ commutes with $P_n$, i.e.  $h_\hb$ is reduced by every $\Hil_n$.
Let then
$$
  E_n=E_n(\hb)=\min\sigma(h_\hb|_{\Hil_n}),\qquad E_0'=E_0'(\hb)=\min\big(\sigma(h_\hb|_{\Hil_0})\setminus\{E_0\}\big),
$$
so $E_0'$ is the second eigenvalue of $h_\hb|_{\Hil_0}$ counted without multiplicity.

Set furthermore
$$
\omega=\sqrt{V''(a)/m}=a\sqrt{2\lambda/m}.
$$
As is well known from  an infinite version of the Perron-Frobenius theorem \cite[Thm. XIII.44]{RSIV} (see also Proposition \ref{prop:gap} below) $E_0$ is a simple eigenvalue of
$h_\hb|_{\Hil_0}$ for $\hb>0$. 

Let $\psi^{(0)}_\hb$ be a corresponding normalised (radial) eigenvector, with arbitrary phase. For $n\neq0$ let $\psi^{(n)}_\hb\in\Hil_n$ be a normalised eigenvector for the lowest eigenvalue $E_n$ of $h_\hb|_{\Hil_n}$, i.e. the ground state of the $n$-th sector, with phase chosen such that\footnote{This is always possible: if $\beta_n\neq0$,
replace $\psi^{(n)}_\hb$ by $e^{-i\arg\beta_n}\psi^{(n)}_\hb$.}
\begin{equation}\label{eq:phase}
  \beta_n(\hb):=\ip{e^{in\varphi}\psi^{(0)}_\hb}{\psi^{(n)}_\hb}\ \ge 0
  \qquad(n\in\Z).
\end{equation}
For $n=0$ this holds automatically, since $\beta_0=\|\psi_\hbar^{(0)}\|^2=1$.
By the same Perron--Frobenius argument as for $E_0$, each $E_n$ is a simple
eigenvalue of $h_\hbar|_{\mathcal H_n}$, so $\psi_\hbar^{(n)}$ is unique up to a
phase, which is fixed by \eqref{eq:phase}. We call
$(\psi_\hbar^{(n)})_{n\in\mathbb Z}$ the \emph{tower of states}.

Following \cite{Anderson1952}, \cite{Tasaki2019}, \cite[Chapter 10.9]{Landsman} (see also \cite{vdVGRL} for the case of $\mathbb{Z}_2$-symmetry), for $N\in\N$ and $\theta\in[0,2\pi)$ we then consider superpositions of the lowest eigenstates in sector $n$ (tower states)
\begin{equation}\label{eq:tower}
\psi^{(N,\theta)}_\hb:=\frac{1}{\sqrt{2N+1}}\sum_{|n|\le N}e^{in\theta}\psi^{(n)}_\hb
=U_{-\theta}\psi^{(N,0)}_\hb 
\end{equation}
 By construction, the vectors $\psi^{(N,\theta)}_\hb$ are normalised and break the rotation symmetry.

\subsection{Husimi measures and the classical limit}\label{sec:husimi}
\noindent
For $(p,q)\in\R^2\times\R^2$, let 
$$
\mathbb{R}^2\ni x\mapsto \phi^{(p,q)}_\hb(x):=(\pi\hb)^{-1/2}e^{-ip\cdot q/2\hb}e^{ip\cdot x/\hb}e^{-|x-q|^2/2\hb}
$$
be the Schr\"odinger coherent state vector in $L^2(\mathbb{R}^2)$.  The one dimensional projection onto the span of these vectors is denoted by
$|\phi^{(p,q)}_\hb\rangle\langle\phi^{(p,q)}_\hb|$.
This projection is used to define the celebrated Berezin quantization map, mapping $C_0(\R^4)$ into the algebra of compact operators $B_\infty(L^2(\mathbb{R}^2))$ with dense range \cite[Chapter II]{Landsman1998}, i.e.
\begin{align*}
&Q^B_\hb: C_0(\R^4)\to B_\infty(L^2(\mathbb{R}^2));\\
&Q^B_\hb(f):=\int f(p,q)|\phi^{(p,q)}_\hb\rangle\langle\phi^{(p,q)}_\hb|\frac{\dd^2 p\dd^2q}{(2\pi\hb)^2},
\end{align*}
where $d^2pd^2q$ is the usual Lebesgue measure on $\R^2\times\R^2$.
It is important to recall that  $Q_\hb^B$ is linear and positive, i.e. $f\geq0 \implies Q^B_\hb(f)\geq 0$. 
The same formula, understood as a weak integral, extends $Q_\hbar^B$ to a linear
and positive map $L^\infty(\mathbb R^4)\to B(L^2(\mathbb R^2))$ with
$Q_\hbar^B(1_{\mathbb R^4})=1_{L^2(\mathbb R^2)}$, although $Q_\hbar^B(f)$ need
not be compact for such $f$.

 It follows that for a state $\omega\in S(B_\infty(L^2(\mathbb{R}^2)))$,  the
 composition $ \omega\circ Q_\hb^B$ is an actual state on $C_0(\R^4)$, i.e. a probability measure on $\R^4$.  A particular choice is the vector state
$\omega_\psi(\cdot):=\langle\psi,(\cdot)\psi\rangle$ with $\psi\in\Hil$, yielding the {\em Husimi measure} on phase space $\R^4$, defined by
\begin{equation}\label{eq:husimi}
  \mu_\psi(\Delta):=\int_\Delta\abs{\ip{\phi^{(p,q)}_\hb}{\psi}}^2\frac{\dd p\dd q}{(2\pi\hb)^2},
  \qquad
  \mu_\psi(f)=\ip{\psi}{Q^B_\hb(f)\psi}\quad(f\in C_0(\R^4)).
\end{equation}
Some of the main features of the Husimi measure are recalled in Section \ref{sec:Husimi}.

We would like to point out to the reader that interesting cases studied in literature of mathematical physics correspond to states that depend on $\hb$, for example, the choice $\psi=\psi_\hb^{(0)}$ describing the ground state of a suitable operator \cite{LMvdV,MvdV} with vector state $\omega_{\psi_\hb^{(0)}}$, and the tracial Gibbs state at inverse temperature $\beta>0$ \cite{vdVGibbs} are often considered. 
\\

With this at hand, we then say that  the net   $(\omega_{\hb})_\hb$ has a {\em classical limit}, and write 
$\omega_{\hb}\to\omega_0$ if 
$$
\omega_{\hb}(f)\to\omega_0(f), \qquad \text{for every $f\in C_0(\R^4)$}
$$ 
and $\omega_0$ induces (via the Riesz--Markov--Kakutani theorem) a probability measure on $\R^4$. In case of vector states this translates to vague convergence of the Husimi measures. These limits coincide with those of the
Wigner transforms of the same states, see e.g.\ \cite{LionsPaul1993} .

The main advantage of this formulation is that the limit may exist even though the
vectors themselves have no limit in $L^2$, as happens for the ground state $\psi_\hb$ of
the harmonic oscillator: as $\hb\to0$ it converges weakly to zero, and hence has no limit
in norm since $\norm{\psi_\hb}=1$, while its Husimi measure converges vaguely to the Dirac
measure $\delta_{(0,0)}$ on phase space.

In this work we specialize this to the vector states induced by the vector $\psi= \psi^{(N,\theta)}_\hb$ defined in \eqref{eq:tower}.

\subsection{Results}\label{sec: results}
We briefly state our main results and interpret them in \S \ref{sec:physint}. Our first result shows that at fixed
$\hb>0$, superpositions of more and more tower states lose all mass in any
bounded region of phase space as $N\to\infty$.
\begin{theorem}\label{thm:A}
Fix $\hb\in(0,1]$ and $\theta$. Then, as $N\to\infty$,
\begin{enumerate}[label=(\roman*)]
\item $\mu_{\psi^{(N,\theta)}_\hb}(f)\to0$ for every $f\in C_0(\R^4)$;
\item $\int g|\psi^{(N,\theta)}_\hb|^2\dd x\to0$ for every $g\in C_0(\R^2)$.
\end{enumerate}
Both statements hold for any choice of phases of the $\psi^{(n)}_\hb$, \textit{cf.} \eqref{eq:phase}. In
particular, $$\lim_{\hb\to0}\lim_{N\to\infty}\mu_{\psi^{(N,\theta)}_\hb}=0$$
vaguely.
\hfill$\diamond$
\end{theorem}

To formulate our second result, we denote by $\delta_z$  the Dirac measure at $z\in\R^4$, and let
$$
  z_\theta:=\big(p=0,\ q=ae_{-\theta}\big)=\big(0,\ a(\cos\theta,-\sin\theta)\big).
$$
Let the Dirichlet kernel be  
$$
D_N(\varphi)=\sum_{|n|\le N}e^{in\varphi}=\frac{\sin((N+\frac12)\varphi)}{\sin(\varphi/2)}
$$
 and consider the Fej\'er kernel of order $2N+1$
\begin{equation}\label{eq:fejer}
  K_N(\varphi):=\frac{|D_N(\varphi)|^2}{2N+1}=\frac{1}{2N+1}\left(\frac{\sin\frac{(2N+1)\varphi}{2}}{\sin\frac{\varphi}{2}}\right)^2.
\end{equation}

The result can now be formulated in the following manner.

\begin{theorem}\label{thm:B}
Under the chosen phase convention \eqref{eq:phase}  the following statements hold true, with limits in the
vague sense:
\begin{enumerate}[label=(\roman*)]
\item For every fixed $N\in\N_0$ and $\theta$,
$$
\lim_{\hb\to0}\mu_{\psi^{(N,\theta)}_\hb}=\mu_0^{(N,\theta)},\qquad
\mu_0^{(N,\theta)}(f):=\frac1{2\pi}\int_0^{2\pi}f\big(0,a\eph\big)K_N(\varphi+\theta)\dd\varphi .
$$
\item $\displaystyle\lim_{N\to\infty}\mu_0^{(N,\theta)}=\delta_{z_\theta}$. Hence
$\displaystyle\lim_{N\to\infty}\lim_{\hb\to0}\mu_{\psi^{(N,\theta)}_\hb}=\delta_{z_\theta}.$
\end{enumerate}
\hfill$\diamond$
\end{theorem}

Notice that for $N=0$, it holds $D_0=1$ and $K_0=1$ so that $\mu_0^{(0,\theta)}$ is $\delta_{p=0}$ times the uniform probability measure on the circle $\{|q|=a\}$, that is, the ground state converges to the rotation-invariant mixture of all classical ground states, which has been proved rigorously in \cite{MvdV}.
\\

Our final theorem treats the joint limit $\hb\to0$, $N\to\infty$.
\begin{theorem}\label{thm:C}
Under the chosen phase convention \eqref{eq:phase}, for $\hb\in(0,\hb_0]$ let $w^{\hb}=(w_n)_{n\in\Z}$ with $w_n=w_n(\hb)\in\C$  and $\sum_n|w_n|^2=1$, and put $c_n:=e^{in\theta}w_n$, $\psi_\hb:=\sum_nc_n\psi^{(n)}_\hb$. Suppose
\begin{equation}\label{eq:jointcond}
 \hb\sum_n(1+n^2)|w_n|^2\to0 \quad\text{and}\quad
\sum_n|w_{n+1}-w_n|^2\to0 \qquad \hb\to0.
\end{equation}
Then $\mu_{\psi_\hb}\to\delta_{z_\theta}$ vaguely. In particular, if $N(\hb)\to\infty$ with $\hb N(\hb)^2\to0$, then $\mu_{\psi^{(N(\hb),\theta)}_\hb}\to\delta_{z_\theta}$ vaguely.
\hfill$\diamond$
\end{theorem}

To prove the theorems we briefly outline the strategy of proofs. In
Section \ref{sec:preliminaries} we provide preliminary basic facts on form
cores, angular-momentum sectors, IMS localisation, the radial reduction near
the circle of minima and Husimi measures. Most of these might be known by the
reader,  we nonetheless provide proofs to be self-contained.

The main non-elementary spectral input is the gap bound demonstrated in
Proposition \ref{prop:gap}, by using a harmonic approximation following
\cite{KPV}, see also \cite{HelfferSjostrand1987} for potential wells that are submanifolds.
Combined with $E_n-E_0\le C_1\hb^2(n^2+\hb)$
(Lemma \ref{lem:energy}), this yields
$\norm{\psi^{(n)}_\hb-e^{in\varphi}\psi^{(0)}_\hb}^2=O(\hb(n^2+\hb))$
(Lemma \ref{lem:overlap}). In Section \ref{sec:approx} this reduces the Husimi measure of tower
superpositions with suitable weights  to  an explicit measure on the circle of classical minima
(Theorem \ref{thm:key}).
Theorems \ref{thm:B} and \ref{thm:C} then follow in
Section \ref{sec:proofs} from the behaviour of the angular densities
$\rho_c$: via the Fej\'er kernel (Lemma \ref{lem:fejer}) for
Theorem \ref{thm:B}, and via convergence of their Fourier coefficients
for Theorem \ref{thm:C}. Theorem \ref{thm:A} is proved independently  of
Theorem \ref{thm:key}.

In the rest of the paper $C,C_1,C_2,\dots$, and $\hb_0\leq 1$ always denote positive constants depending only on $m,\lambda,a$, but not on $n$, $N$, $\theta$ or the weights.

\subsection{Physical interpretations}\label{sec:physint}
This section explains what the results of \S\ref{sec: results} physically mean:
what the tower is physically (\S\ref{sec:physint-rotor}), how the two limits
$\hb\to0$ and $N\to\infty$ are related (\S\ref{sec:physint-limits}), how the
superpositions of tower states evolve in time (\S\ref{sec:physint-dyn}), what
the limit $N\to\infty$ at fixed $\hb$ produces (\S\ref{sec:physint-BH}), and
finally what this implies for the flea mechanism (\S\ref{sec:physint-flea}).

\subsubsection{The tower as a quantum rotor}\label{sec:physint-rotor}
The excitation energies $E_n-E_0$ of the tower are, to leading order, those of a rigid rotor whose moment of
inertia $I=ma^2$ is that of a classical particle on the circle of minima. In the
physics literature such low-lying collective states, whose energies vanish in the
limit and from which symmetry-broken states are formed, are also called the
\emph{thin spectrum} \cite{vanWezel2007}.

\begin{lemma}\label{phys:lem:rotor}
There is $C>0$ such that for $\hb\in(0,\hb_0]$ and all $n\in\mathbb Z$,
$$
  \Bigl|E_n-E_0-\frac{\hb^2n^2}{2ma^2}\Bigr|
  \le  C \frac{\hb^2n^2}{2ma^2}\Bigl(\hb^{1/2}+\hb|n|\Bigr)+C\hb^3 .
$$
In particular $E_n-E_0=\frac{\hb^2n^2}{2ma^2}(1+o(1))+O(\hb^3)$, uniformly in
$n$ with $\hb n\to0$.
\end{lemma}
\begin{proof}
The case $n=0$ is trivial, so let $n\neq0$. 

For the upper bound, let $\chi$ be as in the proof of Lemma
\ref{lem:energy}(i) and put $f:=\chi\psi^{(0)}_\hb$, so that
$\|f\|^2\ge\frac12$. By \eqref{eq;var} and the estimates in that proof,
$$
  E_n-E_0\le C\hb^3+\frac{\hb^2n^2}{2m}\frac{\|r^{-1}f\|^2}{\|f\|^2}.
$$
Since $r\ge a/4$ on $\operatorname{supp}\chi$, we have
$|r^{-2}-a^{-2}|\le C|r-a|$ there. Hence, by Cauchy--Schwarz and Lemma
\ref{lem:energy}(ii),
$$
  \frac{\|r^{-1}f\|^2}{\|f\|^2}
  \le\frac1{a^2}+2C\int\bigl||x|-a\bigr|\,|\psi^{(0)}_\hb|^2\,\mathrm dx
  \le\frac1{a^2}+C\hb^{1/2}.
$$
Since $\hb^3\le\hb^{1/2}\hb^2n^2$, the upper bound follows.

For the lower bound, \eqref{eq:shift} gives
$$
E_n-E_0\ge\frac{\hb^2n^2}{2m}\|\psi^{(n)}_\hb/r\|^2.
$$
 By convexity,
$r^{-2}\ge a^{-2}-2a^{-3}(r-a)$, and as in the proof of
Lemma \ref{lem:energy}(ii),
$$
\int(|x|-a)^2|\psi^{(n)}_\hb|^2\mathrm dx\le\frac{4E_n}{\lambda a^2}
\le C(\hb+\hb^2n^2),
$$
 by Proposition \ref{prop:gap}(i) and
Lemma \ref{lem:energy}(i). Cauchy--Schwarz then gives a relative error
$O(\hb^{1/2}+\hb|n|)$.
\end{proof}

Writing $\ell:=\hb n$, we note that every $\psi=R(r)e^{in\varphi}\in\Hil_n$
satisfies
$$
-i\hb\partial_\varphi\psi=\hb n\psi=\ell\psi ,
$$
so $\ell$ is the angular momentum of the $n$-th sector. The lemma above thus says
that $E_n-E_0\approx\ell^2/2I$ as long as $\ell\to0$.
This is the kinetic energy of a classical particle that moves along the circle
of minima with angular momentum $\ell$.
Indeed, by \eqref{eq:shift}, $h_\hb$ on $\Hil_n$ differs from $h_\hb$ on
$\Hil_0$ only by the rotational term $\hb^2n^2/2mr^2$, and $r\approx a$ at low
energy.
All other excitations lie at least $\frac12\hb\omega$ above $E_0$. Here $\hb\omega$ is, to leading order, the level spacing of the radial oscillation around $r=a$.
For $n=0$ this is Proposition \ref{prop:gap}(iii). For $n\neq0$,
\eqref{eq:shift} and the min--max principle show that the second eigenvalue of
$h_\hb|_{\Hil_n}$ is at least $E_0'$. Thus, as long as $\hb n^2\to0$, the
excitation energies $E_n-E_0$ of the tower are much smaller than those of all
other excitations.
\\

The tower is therefore the analogue of Anderson's tower of states for the
Heisenberg antiferromagnet \cite{Anderson1952}. There the excitation energies
are proportional to  $S(S+1)/V$, with $S$ the total spin and $V$ the volume, which are the energies of a
rotor in three dimensions \cite[\S4.4.2]{Sandvik2010}. Here they are up
to leading order, those of a planar rotor proportional to $n^2$, and they are much smaller than the radial excitation energies if $\hb n^2\ll1$. The relation with
Tasaki's lattice setting is discussed in the following remark.

\begin{remark}\label{rmk:tasaki}
We add the following comments on the three theorems.
\begin{enumerate}[label=(\alph*)]
\item 
The situation is closely analogous to the lattice setting of Tasaki \cite{KomaTasaki1994,Tasaki2019}.
There, long-range order in the finite-volume ground state on a lattice of linear
size $L$, with $V=L^d$ sites, yields low-lying trial states $\Gamma^M_L$, defined
for $|M|\le C\sqrt V$, with excitation energies at most $O(M^2/V)$, where $V$ is
the volume (not to be confused with the potential as used in the present work).
These imply the existence of a tower of energy eigenstates $\Psi^M_L$ with the
same bound \cite[Cor. 3.2]{Tasaki2019}.
The symmetry-breaking states are uniform superpositions of the $\Gamma^M_L$ with
$|M|\le M_{\max}$, obtained either by first letting $L\to\infty$ and then
$M_{\max}\to\infty$ \cite[Cor. 2.9]{KomaTasaki1994}, or jointly with
$M_{\max}=M_{\max}(L)\to\infty$ sufficiently slowly
\cite[Thm. 3.3]{Tasaki2019}. No explicit rate is given there.
 Comparing $h_\hb$ with the energy per site
$\hat H_L/V$, this corresponds to our setting under
$$
V^{-1}\leftrightarrow\hb,\qquad M\leftrightarrow n,\qquad
M_{\max}\leftrightarrow N .
$$
In particular, $N$ is not a system size: that role is played by $\hb^{-1}$. The
restriction $M_{\max}\le C\sqrt V$ becomes $\hb N^2\le\mathrm{const}$, and
within this regime Theorem \ref{thm:C} provides an explicit admissible rate,
$\hb N^2\to0$.

Two differences should be noted. First, a finite lattice has only finitely many
tower states, so the limit $N\to\infty$ at fixed $\hb$, and with it the escape
of mass in Theorem \ref{thm:A}, has no analogue there. Second, the $\Gamma^M_L$
are trial states, obtained by repeatedly applying an order operator to the
ground state, whereas our $\psi^{(n)}_\hb$ are exact eigenvectors, the counterparts of
$\Psi^M_L$. In our
setting the role of the order operator is played by multiplication by
$e^{\pm i\varphi}$, which maps $\Hil_n$ to $\Hil_{n\pm1}$, i.e. raises/lowers the angular momentum $-i\hb\partial_\varphi$ by $\hb$, like $\hat O^\pm_L$ raises/lowers
the conserved charge by one \cite[Eq. (3.4)]{Tasaki2019}.  The counterparts of Tasaki's trial states are thus the vectors
$e^{in\varphi}\psi^{(0)}_\hb$, cut off near the origin to have finite energy (see
the proof of Lemma \ref{lem:energy}). By Lemma \ref{lem:overlap},
$e^{in\varphi}\psi^{(0)}_\hb$ is close to $\psi^{(n)}_\hb$ in $L^2$ if $\hb n^2$
is small.

\item By Theorem \ref{thm:C}, no separate limit $N\to\infty$ is needed: for each
$\hb$ one may take the single vector
$\psi_\hb=\sum_nw_ne^{in\theta}\psi^{(n)}_\hb$ with weights $w_n=w_n(\hb)$
satisfying \eqref{eq:jointcond}. Examples are the uniform weights
$w_n=(2N+1)^{-1/2}\mathbf 1_{|n|\le N}$ with $N=N(\hb)\to\infty$ and
$\hb N^2\to0$, and the Gaussian weights of Example \ref{ex:gauss} below, e.g. with
$N(\hb)=\hb^{-1/4}$, which involve all sectors and give a smooth angular profile.

\item The condition $\hb N^2\to0$ is sufficient, but presumably not optimal. Indeed, the bound in Lemma \ref{lem:overlap} is obtained by dividing the
energy difference $O(\hbar^2(n^2+\hbar))$ by the radial gap of order $\hbar$,
and is probably not sharp. Since the angular momenta $\hb n$ must vanish for the $p$-marginal to
concentrate at $p=0$, the condition $\hb N\to0$ is necessary for the uniform
weights. We expect that,
together with $N\to\infty$, it is also sufficient, but we do not pursue this in
this work.
\end{enumerate}
\hfill$\diamond$
\end{remark}

\begin{example}\label{ex:gauss}
Let $w_n=Z_N^{-1/2}e^{-n^2/4N^2}$ with $Z_N=\sum_ne^{-n^2/2N^2}$, so that $N$ is the
``width'' of the weights. An elementary comparison of sums with integrals gives
$\sum_nn^2w_n^2=N^2(1+o(1))$ and $\sum_n(w_{n+1}-w_n)^2=O(N^{-2})$ as
$N\to\infty$. Hence \eqref{eq:jointcond} holds whenever $N(\hb)\to\infty$ and
$\hb N(\hb)^2\to0$, exactly as for the uniform weights. Then
$\psi_\hb=\sum_nw_ne^{in\theta}\psi^{(n)}_\hb$ is a unit vector in $\Hil$ for
each $\hb$, involving all sectors, so no separate limit $N\to\infty$ is involved, and $\mu_{\psi_\hb}\to\delta_{z_\theta}$ vaguely
as $\hb\to0$ by Theorem \ref{thm:C}.
\hfill$\diamond$
\end{example}

\subsubsection{Order of the limits}\label{sec:physint-limits}
For small $\hb$, the ground state energy satisfies
$E_0\le\hb\omega\to0$, so the particle is confined to the circle of minima
$r=a$, up to a distance of order $\sqrt\hb$ (Lemma \ref{lem:energy}(ii)).
Since radial excitations cost an energy of order $\hb\omega$
(Proposition \ref{prop:gap}(iii)), whereas rotations only cost
$E_n-E_0=O(\hb^2(n^2+\hb))$ (Lemma \ref{lem:energy}(i)), at low energy only
the angle $\varphi$ along the circle remains as a degree of freedom.

As highlighted in the introduction, the desired classical limit is a pure classical ground state, i.e. a Dirac measure $\delta_{(0,q)}$ with
$|q|=a$: a particle at rest at one point of the circle, rather than a mixture of
such states. For $\hb>0$ this is impossible for a quantum state, by the uncertainty
principle, so it can only be reached in the limit.

For the superpositions $\psi^{(N,\theta)}_\hb$, the two properties of such a
state, a sharp angle and zero momentum, are controlled by $N$ and $\hb$. The
number $N$ determines how sharply the angle is localised: we have
$\eta_\hb:=\hb\bigl(1+\tfrac{N(N+1)}3\bigr)=O(\hb N^2)$ (see \S\ref{sec:approx}), so by
\eqref{eq:step1} the angular density is approximately the Fej\'er kernel
$K_N(\varphi+\theta)/2\pi$ as long as $\hb N^2$ is small. This kernel has a peak
at $\varphi=-\theta$ of width $\sim1/N$, so a larger $N$ localises the angle more
precisely. Since a large $N$ also introduces angular momenta up to $\hb N$, the
particle is at rest in the limit only if $\hb N\to0$. For this reason
$N\to\infty$ has to be combined with $\hb\to0$, and the order of the two limits
matters:

\begin{itemize}
\item[-] $\lim_{N\to\infty}\lim_{\hb\to0}$: For fixed $N$, all angular momenta
  $\hb n$ vanish as $\hb\to0$, while the angular density has a peak of width $\sim1/N$
  (Theorem \ref{thm:B}(i)). The limit $N\to\infty$ then sharpens it to a point,
  so a pure classical ground state is reached (Theorem \ref{thm:B}(ii)).
\item[-] $\lim_{\hb\to0}\lim_{N\to\infty}$: At fixed $\hb$, arbitrarily large
  angular momenta are added. The mass escapes to infinity and the energy diverges
  (since $E_n\to\infty$ as $|n|\to\infty$), so no classical ground state is
  reached (Theorem \ref{thm:A}).
\item[-] Jointly, $N\to\infty$ and $\hb\to0$ such that $\hb N^2\to0$: The
  particle is localised at one point, and since $\hb N\le\hb N^2\to0$ all
  its angular momenta vanish, so it is at rest. A pure classical ground state is
  reached (Theorem \ref{thm:C}).
\end{itemize}

For the comparison with lattice systems, where the second case does not occur,
see Remark \ref{rmk:tasaki}(a).

\subsubsection{Correspondence principle and dynamics}\label{sec:physint-dyn}
The limit $N\to\infty$ should not be confused with Bohr's correspondence
principle, which concerns large quantum numbers. In our model these correspond to
$\hb\to0$ and $\hb n\to\ell$ for a fixed $\ell\neq 0$. Let $r(\ell)$ be the radius of the
classical circular orbit with angular momentum $\ell$,  i.e. the points where the effective potential $V(r)+\ell^2/2mr^2$ attains its minimum.
Heuristically, $E_n$ then converges to the energy $V(r(\ell))+\ell^2/(2mr(\ell)^2)$ of this orbit,
and one expects for the transition frequencies
$$
  \frac{E_{n+1}-E_n}{\hb}\;\longrightarrow\;\frac{\ell}{mr(\ell)^2},
$$
which is the angular velocity on this orbit.  A superposition $\sum_nc_n\psi^{(n)}_\hb$ whose coefficients are concentrated on
$n$ close to some $n_0$, where $\hb n_0\to\ell\neq0$ and $\hb|n-n_0|\to0$,
rotates approximately rigidly with these transition frequencies, which all tend to
the same limit. This suggests that such superpositions, if they involve sufficiently many $n$ to
localise the angle, describe a particle moving
along this orbit, \textit{cf.} the description of a moving electron by a superposition of
many highly excited states of the hydrogen atom. This case is not covered by our results, it would
be interesting to establish this correspondence rigorously, e.g. via a 
harmonic approximation around $r(\ell)$, uniformly in $\ell$, and we leave this
for future work.

The superpositions in Theorem \ref{thm:C} correspond to $\ell=0$, e.g. $n_0=0$
for the states $\psi^{(N,\theta)}_\hb$, and describe a particle at rest: the
limit point $z_\theta$ is an equilibrium of the classical flow. The quantum states
are not stationary, but they remain localised at $z_\theta$ for times $T_\hb$
that may tend to infinity as $\hb\to0$:

\begin{corollary}\label{phys:cor:dynamics}
Under the assumptions of Theorem \ref{thm:C}, let
$\psi_\hb(t)=e^{-ith_\hb/\hb}\psi_\hb$ and
$\eta_\hb=\hb\sum_n(1+n^2)|w_n|^2$, and let $T_\hb>0$ satisfy
$T_\hb\eta_\hb\to0$. Then $\mu_{\psi_\hb(t)}\to\delta_{z_\theta}$
vaguely, uniformly in $|t|\le T_\hb$. Moreover,
$\langle\psi_\hb,h_\hb\psi_\hb\rangle-E_0\le C_1\hb\eta_\hb=o(\hb)$.
\end{corollary}
\begin{proof}
By Lemma \ref{lem:energy}(i) and $\hb\le1$,
$\sum_n|w_n|^2(E_n-E_0)\le C_1\hb^2\sum_n|w_n|^2(n^2+\hb)\le C_1\hb\eta_\hb$,
which is the last claim. Since $|e^{ix}-1|^2\le2|x|$, for $|t|\le T_\hb$,
$$
  \|e^{itE_0/\hb}\psi_\hb(t)-\psi_\hb\|^2
  =\sum_n|w_n|^2\bigl|e^{-it(E_n-E_0)/\hb}-1\bigr|^2
  \le\frac{2T_\hb}{\hb}\sum_n|w_n|^2(E_n-E_0)
  \le2C_1T_\hb\eta_\hb\to0 .
$$
The phase $e^{itE_0/\hb}$ does not change the Husimi measure, so the first claim
follows from Lemma \ref{lem:husimi}(iv) and Theorem \ref{thm:C}.
\end{proof}

In other words, up to times $T_\hb$ the symmetry-broken state remains at the point $z_\theta$, like a classical particle at rest.

\subsubsection{Escape of mass as $N\to\infty$ at fixed $\hb$}\label{sec:physint-BH}
Theorem \ref{thm:A}(i) says that the mass of $\psi^{(N,\theta)}_\hb$ leaves every bounded region of \emph{phase space}. Part (ii) is stronger: the mass
leaves every bounded region of \emph{configuration space}, so the probability of finding the particle in any bounded region tends to zero as $N\to\infty$, independently of the momentum. Both parts
concern test functions vanishing at infinity, which cannot detect where the mass goes. It is therefore natural to ask what happens to the states
$\omega_N:=\ip{\psi^{(N,\theta)}_\hb}{\cdot\psi^{(N,\theta)}_\hb}$ on
larger algebras. We write $B_\infty(\Hil)$ for the compact operators, and
regard $L^\infty(\R^2)\subset B(\Hil)$ as multiplication operators.  The following statements can be made.

\begin{proposition}\label{phys:prop:Ninfty}
Fix $\hb\in(0,1]$ and $\theta$.
\begin{enumerate}
\item[(a)] $\omega_N(K)\to0$ for every $K\in B_\infty(\Hil)$.
\item[(b)] The sequence $(\omega_N)$ has weak$^*$ cluster points in the state
  space of $B(\Hil)$. Every cluster point $\omega$ is a singular state, i.e.\
  $\omega|_{B_\infty(\Hil)}=0$, and $\omega\neq0$. The sequence itself does
  not converge  weak$^*$: there is a
$g\in L^\infty(\R^2)$ for which $\omega_N(g)$ does not converge.
\item[(c)] Every cluster point $\omega$ satisfies $\omega(g)=0$ for all
  $g\in L^\infty(\R^2)$ with bounded support.
\end{enumerate}
\end{proposition}

\begin{proof}
We write $\psi^N=\psi^{(N,\theta)}_\hb$.

(a) By the proof of Theorem \ref{thm:A}(i), $\psi^N\rightharpoonup0$ weakly.
Since $K$ is compact, $\norm{K\psi^N}\to0$, and
$|\omega_N(K)|\le\norm{K\psi^N}$.

(c) Let $g$ vanish outside $\{|x|\le\varrho\}$. By \eqref{upperbounds2} appearing in the proof of Theorem \ref{thm:A} below,
$$
  |\omega_N(g)|\le\norm g_\infty\int_{|x|\le\varrho}|\psi^N|^2\dd x\to0 ,
$$
hence $\omega(g)=0$ for every cluster point $\omega$.

(b) The state space of $B(\Hil)$ is weak$^*$ compact, so cluster points $\omega$ exist and are states.
By (a), each of them vanishes on $B_\infty(\Hil)$.  For the last claim it suffices to find $g\in L^\infty(\R^2)$ such that
$\omega_N(g)$ does not converge. Put $\varrho_0=1$. By  \eqref{upperbounds2} and
$\norm{\psi^N}=1$, we can choose
$N_1<N_2<\dots$ and $\varrho_1<\varrho_2<\dots$ with $\varrho_j\to\infty$, such
that
$$
  \int_{\varrho_{j-1}<|x|\le\varrho_j}|\psi^{N_j}|^2\dd x\ \ge\ 1-\frac1j.
$$
Let now $g$ be the indicator function of
$\bigcup_{j\ \mathrm{even}}\{\varrho_{j-1}<|x|\le\varrho_j\}$. Then
$\omega_{N_j}(g)\ge1-\frac1j$ for even $j$ and $\omega_{N_j}(g)\le\frac1j$ for
odd $j$, and thus $(\omega_N(g))$ does not converge.
\end{proof}

So the limit $N\to\infty$ at fixed $\hb$ in Theorem \ref{thm:A} is the zero
measure only because it is tested on functions vanishing at infinity. On
$B(\Hil)$ and  on $L^\infty(\R^2)$, no mass is lost: the cluster points
are states, but they live ``at spatial infinity'', by part (c), and they are not
unique, by part (b). Physically, the mass escapes because the tower states with
large angular momentum are driven outwards, \textit{cf.}
\eqref{eq:escape at infinity} in the proof of Theorem \ref{thm:A}(ii).

\subsubsection{The flea for the Mexican hat}\label{sec:physint-flea}
We now highlight the flea mechanism in the case of the Mexican hat potential.
To this avail, we perturb $h_\hb$ by a small ``flea'' and consider
$$
 h^\varepsilon_\hb:=h_\hb+\varepsilon_\hb W,\qquad W\in C_b(\R^2)\ \text{real},
 \qquad 0<\varepsilon_\hb\to0 .
$$
Let $\Psi_\hb$ be a normalised ground state of $h^\varepsilon_\hb$, and let
$W_0(\varphi):=W(a\eph)$ be the restriction of the flea to the circle of
minima. By Lemma \ref{phys:lem:rotor}, the flea has to compete with the tower
spacing $E_1-E_0\approx\hb^2/2ma^2$. The following theorem makes this precise.

\begin{theorem}\label{phys:thm:flea}
As $\hb\to0$, the following hold in the vague sense.
\begin{enumerate}[label=(\roman*)]
\item If $\varepsilon_\hb/\hb^2\to0$, then
  $\mu_{\Psi_\hb}\to\mu_0^{(0,0)}$, the uniform measure on the circle.
\item If $W=0$ in a neighbourhood of the circle $\{|x|=a\}$, then
  $\mu_{\Psi_\hb}\to\mu_0^{(0,0)}$, whatever the rate of
  $\varepsilon_\hb\to0$.
\item If $\varepsilon_\hb/\hb^2\to\infty$ and $W_0$ attains its minimum only at
  $\varphi_0$, then $\mu_{\Psi_\hb}\to\delta_{(0,ae_{\varphi_0})}$.
\end{enumerate}
\end{theorem}

\begin{proof}
We first combine our earlier results to show that the unperturbed
ground state $\psi^{(0)}_\hb$ is separated from the rest of the spectrum of $h_\hb$
by a gap of order $\hb^2$, so that every state with energy close to $E_0$ is close
to $\psi^{(0)}_\hb$.

As in Lemma \ref{lem:shift},  removing a factor $e^{\pm i\varphi}$ does
not increase the energy, so $E_n\ge E_1=E_{-1}$ for $n\ne0$. Hence, by the
definition of $E_0'$, the spectrum of $h_\hb$ other than $E_0$ lies above
$\min(E_1,E_0')$. By Lemma \ref{phys:lem:rotor}, $E_1-E_0\ge c\hb^2$, and by
Proposition \ref{prop:gap}(iii), $E_0'-E_0\ge\frac12\hb\omega\ge c\hb^2$, for some
$c>0$ and $\hb$ small. With $P=|\psi^{(0)}_\hb\rangle\langle\psi^{(0)}_\hb|$, the
spectral theorem therefore gives the desired gap
\begin{equation}\label{phys:eq:gap}
 q_\hb(\psi)\ge E_0+c\hb^2\norm{(1-P)\psi}^2\qquad(\psi\in\Q,\ \norm\psi=1).
\end{equation}

Comparing $\Psi_\hb$ with a normalised trial state $\phi\in\Q$ gives
\begin{equation}\label{phys:eq:var}
 q_\hb(\Psi_\hb)+\varepsilon_\hb\ip{\Psi_\hb}{W\Psi_\hb}
 \le q_\hb(\phi)+\varepsilon_\hb\ip{\phi}{W\phi} .
\end{equation}
Both these inequalities are exploited to prove the theorem.
\\

(i) Take $\phi=\psi^{(0)}_\hb$. Then \eqref{phys:eq:gap} and
\eqref{phys:eq:var} give
$$
c\hb^2\norm{(1-P)\Psi_\hb}^2\le2\varepsilon_\hb\norm W_\infty,
$$
 so
$\norm{(1-P)\Psi_\hb}\to0$.  Choosing the phase of $\Psi_\hb$ such that
$\ip{\psi^{(0)}_\hb}{\Psi_\hb}\ge0$  (\textit{cf.} \eqref{eq:phase} and comments), we get
$\norm{\Psi_\hb-\psi^{(0)}_\hb}^2\le2\norm{(1-P)\Psi_\hb}^2\to0$, and the claim
follows from Lemma \ref{lem:husimi}(iv) and Theorem \ref{thm:B}(i) with $N=0$.
\\

(ii) Let $W=0$ on $\{||x|-a|<d\}$, where we may assume $d<a$. Let $\chi$ be
smooth and radial with $\chi=0$ on $\{||x|-a|\le d/2\}$ and $\chi=1$ on
$\{||x|-a|\ge d\}$. On $\operatorname{supp}\chi$ we have $V+\varepsilon_\hb W\ge v$
for some $v>0$ and small $\hb$, while the ground state energy of
$h^\varepsilon_\hb$ is at most $E_0+\varepsilon_\hb\norm W_\infty\to0$.
Lemma \ref{lem:IMS}(i), whose proof also applies to $h^\varepsilon_\hb$, therefore
gives
$$
 \int_{||x|-a|\ge d}|\Psi_\hb|^2\dd x\le\norm{\chi\Psi_\hb}^2\le C\hb^2 ,
$$
and the same holds for $\psi^{(0)}_\hb$. Since $W$ vanishes on
$\{||x|-a|<d\}$, both $|\ip{\Psi_\hb}{W\Psi_\hb}|$ and
$|\ip{\psi^{(0)}_\hb}{W\psi^{(0)}_\hb}|$ are at most $C\norm W_\infty\hb^2$. Hence
\eqref{phys:eq:gap} and \eqref{phys:eq:var} with $\phi=\psi^{(0)}_\hb$ give
$c\hb^2\norm{(1-P)\Psi_\hb}^2\le C\varepsilon_\hb\hb^2$, so
$\norm{(1-P)\Psi_\hb}^2\le C\varepsilon_\hb\to0$, and we conclude as in (i).
\\

(iii) Choose $N=N(\hb)\to\infty$ with $\hb N^2\to0$ and
$N^2\hb^2/\varepsilon_\hb\to0$, and take the tower state
$\phi=\psi^{(N,-\varphi_0)}_\hb$. By Lemma \ref{lem:energy}(i),
$q_\hb(\phi)-E_0\le C\hb^2N^2$. Since $q_\hb(\Psi_\hb)\ge E_0$,
\eqref{phys:eq:var} gives
$$
 \ip{\Psi_\hb}{W\Psi_\hb}\le\ip{\phi}{W\phi}+C\frac{\hb^2N^2}{\varepsilon_\hb} .
$$
By \eqref{eq:step1}, Lemma \ref{lem:energy}(ii) and Lemma \ref{lem:fejer},
$\ip{\phi}{W\phi}\to W_0(\varphi_0)$, hence
$$
\limsup_{\hb\to0}\ip{\Psi_\hb}{W\Psi_\hb}\le W_0(\varphi_0)=\min W_0.
$$
On the other hand, \eqref{phys:eq:var} with $\phi=\psi^{(0)}_\hb$ gives
$$
q_\hb(\Psi_\hb)\le E_0+2\varepsilon_\hb\norm W_\infty\to0,
$$
since $E_0\le\hb\omega$ by Proposition \ref{prop:gap}(i). By
\eqref{eq:quadform}, which also holds on $\Q$
$$
q_\hb(\Psi_\hb)=\frac{1}{2m}\norm{\hb\nabla\Psi_\hb}^2+\int V|\Psi_\hb|^2\dd x ,
$$
and thus  $\int V|\Psi_\hb|^2\dd x\to0$ and
$\norm{\hb\nabla\Psi_\hb}\to0$.
Since $V(x)\to\infty$ as $|x|\to\infty$ and $V$ vanishes only on the circle, the
measures $|\Psi_\hb|^2\dd x$ are tight, and each of their weak limit points
$\nu$ is a probability measure on the circle with $\int W\dd\nu\le\min W_0$.
As $\int Wd\nu=\int W_0d\nu\ge\min W_0$ for every probability measure on the circle, with
equality only if $\nu$ is concentrated on the set where $W_0$ is minimal,  we get
$\nu=\delta_{ae_{\varphi_0}}$. 
Hence 
$$|\Psi_\hb|^2\dd x\to\delta_{ae_{\varphi_0}}$$
weakly.  By Lemma \ref{lem:husimi}(ii) and since $g*G_\hb\to g$ uniformly for
$g\in C_0(\R^2)$ (\textit{cf.} Eq. \eqref{eq:step33}), the $q$-marginal of $\mu_{\Psi_\hb}$ converges
to $\delta_{ae_{\varphi_0}}$. Finally, by Lemma \ref{lem:husimi}(iii)
$$\int|p|^2d\mu_{\Psi_\hbar}=\|\hbar\nabla\Psi_\hbar\|^2+\hbar \to 0.$$
As a result, $\mu_{\Psi_\hb}\to\delta_{(0,ae_{\varphi_0})}$ which proves the claim.
\end{proof}

In other words, a flea for the Mexican hat must touch the circle of minima, by (ii). It
also has to compete with the tower spacing, which is of order $\hb^2$: it fails
if $\varepsilon_\hb\ll\hb^2$, by (i), whereas it localises the ground state if
$\varepsilon_\hb\gg\hb^2$ and $W_0$ has a unique minimum, by (iii). It may
nevertheless vanish in the limit, e.g.\ $\varepsilon_\hb=\hb$. This explains
why a flea similar to that of the double well did not localise the ground state
in \cite[\S4]{vandeVen2023}: it either stays away from the circle or is too
weak. For a positive bump on the circle, the minimum of $W_0$ is not unique, so
(iii) does not apply either, whereas a small single well centred on the circle
does localise the ground state at its centre if
$\varepsilon_\hb/\hb^2\to\infty$.

For the double well the situation is different: the tunnelling splitting is
exponentially small, so that even a flea away from the
minima, whose effect on the energy is also exponentially small, can dominate it
and localise the ground state, provided the flea is suitably located.  The condition $\varepsilon_\hb/\hb^2\to\infty$ is the analogue of the one for
the double well and the Curie--Weiss model in \cite{vdVGRL}: the energy gap has
to vanish more rapidly than the perturbation. Theorem \ref{phys:thm:flea} thus
extends the flea mechanism to a continuous symmetry, a question left open in
\cite[\S5]{vdVGRL}.

The flea and the tower of states are thus complementary rather than competing
mechanisms. Both lead to a single classical ground state in the limit: the tower
provides low-energy states that become localised at a point of the circle, as
used in the proof of (iii), and the flea selects this point, so that the perturbed ground state itself localises. Since a
superposition of a fixed finite number of tower states cannot localise at a
point, the flea has to couple an unbounded number of sectors as $\hb\to0$, in
contrast to the double well, where two states suffice
(Remark \ref{rem:doublewell}).

\section{Auxiliary results}\label{sec:preliminaries}
\noindent
\subsection{Form cores, angular momentum sectors and localization}
We recall and prove some preliminary  (mostly known) results on form cores and angular structures. 
The first lemma turns out to be useful and shows that, since $C_c^\infty(\R^2)$ is a form core also $C_c^\infty(\R^2\setminus\{0\})$ is a form core. 

\begin{lemma}\label{lem:core}
$\mathcal D:=C_c^\infty(\R^2\setminus\{0\})$ is a form core for $q_\hb$, and $\mathcal D_n:=P_n\mathcal D\subset\mathcal D\cap\Hil_n$ is a form core for $q_\hb|_{\Q\cap\Hil_n}$.
\end{lemma}

\begin{proof}
The argument for the first statement goes as follows. Note that by definition $C_c^\infty(\R^2)$ is a form core.  We now promote this to $ \mathcal D$, for which it is sufficient to approximate a fixed $\psi\in C_c^\infty(\R^2)$ in $\norm{\cdot}_q$ by elements of $\mathcal D$. To this avail, let  $0<\varepsilon<1$ and consider the function $\chi_\varepsilon$ defined by
$$
\chi_\varepsilon(x):=
\begin{cases}
0, & |x|\le\varepsilon^2,\\[4pt]
\dfrac{\log\!\big(|x|/\varepsilon^2\big)}{\log(1/\varepsilon)}, & \varepsilon^2<|x|<\varepsilon,\\[10pt]
1, & |x|\ge\varepsilon .
\end{cases}
$$
Then $\chi_\varepsilon\psi$ vanishes near the origin, and we claim that it approximates $\psi$ in the sense
\begin{equation}\label{eq:cutoffgoal}
  \norm{\chi_\varepsilon\psi-\psi}^2
  +\frac{\hb^2}{2m}\norm{\nabla(\chi_\varepsilon\psi-\psi)}^2
  +\int_{\R^2}V|\chi_\varepsilon\psi-\psi|^2dx
  \;\longrightarrow\;0\qquad(\varepsilon\to0).
\end{equation}
To prove this, notice that $0\le\chi_\varepsilon\le1$, and $\chi_\varepsilon$ is Lipschitz and smooth
outside the circles $|x|=\varepsilon^2$ and $|x|=\varepsilon$. In particular
$\chi_\varepsilon\psi\in H^1(\R^2)$. The weak gradient of $\chi_\varepsilon$ vanishes a.e.\ outside the annulus
$A_\varepsilon:=\{\varepsilon^2<|x|<\varepsilon\}$, and on $A_\varepsilon$, with $r=|x|$,
$$
|\nabla\chi_\varepsilon(x)| = \Big|\frac{d\chi_\varepsilon}{dr}\Big|
= \frac{1}{r\log(1/\varepsilon)} .
$$
In polar coordinates,
$$
\norm{\nabla\chi_\varepsilon}^2
= \int_0^{2\pi}\!\!\int_{\varepsilon^2}^{\varepsilon}
  \frac{rdrd\varphi}{r^2\log^2(1/\varepsilon)}
= \frac{2\pi}{\log^2(1/\varepsilon)}\int_{\varepsilon^2}^{\varepsilon}\frac{dr}{r}
= \frac{2\pi}{\log(1/\varepsilon)} .
$$
Put $M_\psi:=\max_{\operatorname{supp}\psi}V<\infty$. Since $0\le1-\chi_\varepsilon\le1$
and $1-\chi_\varepsilon$ vanishes outside $B_\varepsilon:=\{|x|<\varepsilon\}$, which has
measure $\pi\varepsilon^2$, we get
$$
\norm{\chi_\varepsilon\psi-\psi}^2
\le \pi\varepsilon^2\norm{\psi}_\infty^2 ,
\qquad
\int_{\R^2} V|\chi_\varepsilon\psi-\psi|^2dx
\le M_\psi\pi\varepsilon^2\norm{\psi}_\infty^2 ,
$$
and, from
$\nabla(\chi_\varepsilon\psi)-\nabla\psi
= -(1-\chi_\varepsilon)\nabla\psi + \psi\nabla\chi_\varepsilon$,
$$
\norm{\nabla(\chi_\varepsilon\psi)-\nabla\psi}
\le \sqrt{\pi}\varepsilon\norm{\nabla\psi}_\infty
  + \norm{\psi}_\infty\Big(\frac{2\pi}{\log(1/\varepsilon)}\Big)^{1/2}.
$$
All these three terms tend to $0$ as $\varepsilon\to0$.   Hence \eqref{eq:cutoffgoal} holds.

Since $\chi_\varepsilon\psi$ is not smooth, we mollify it. It is supported in the compact set
$K_\varepsilon:=\operatorname{supp}\psi\cap\{|x|\ge\varepsilon^2\}$. For a standard mollifier $j_\delta$
with $0<\delta<\varepsilon^2/2$, the functions $f_\delta:=j_\delta*(\chi_\varepsilon\psi)$ are smooth and
supported in $\{x:\operatorname{dist}(x,K_\varepsilon)\le\varepsilon^2/2\}\subset\{|x|\ge\varepsilon^2/2\}$,
so $f_\delta\in\mathcal D$, and $f_\delta\to\chi_\varepsilon\psi$ in $H^1$ as $\delta\to0$.

Since $f_\delta-\psi\in C_c^\infty(\R^2)$, its form norm is given by the integral expression in
\eqref{eq:cutoffgoal} with $\chi_\varepsilon\psi$ replaced by $f_\delta$. Since
$f_\delta\to\chi_\varepsilon\psi$ in $H^1$ and $V$ is bounded on the supports, the reverse triangle
inequality shows that, as $\delta\to0$, $\|f_\delta-\psi\|_q^2$ converges to the left-hand side of
\eqref{eq:cutoffgoal}. Hence, choosing first $\varepsilon$ and then $\delta$ small, $\norm{f_\delta-\psi}_q$ becomes
arbitrarily small. Since $f_\delta\in\mathcal D$, this proves the first claim.
\\\\
\noindent
For the second statement, recall that $\Q=D(h_\hb^{1/2})$ and
$\norm{\psi}_q=\norm{(h_\hb+1)^{1/2}\psi}$. Since $P_n$ commutes with $h_\hb$, it commutes with
$(h_\hb+1)^{1/2}$; hence $P_n\Q\subset\Q$ and
$$
\norm{P_n\psi}_q=\norm{(h_\hb+1)^{1/2}P_n\psi}=\norm{P_n(h_\hb+1)^{1/2}\psi}\le\norm{\psi}_q
\qquad(\psi\in\Q).
$$
Moreover, $\mathcal D_n=P_n\mathcal D\subset\mathcal D\cap\Hil_n$: for $f\in\mathcal D$ we have
$P_nf\in\Hil_n$, $P_nf$ is smooth by differentiation under the integral, and it is supported in
the compact set $\bigcup_{\alpha\in[0,2\pi]}R_\alpha(\operatorname{supp}f)$, which does not contain
the origin since rotations preserve $|x|$.

Finally, let $\psi\in\Q\cap\Hil_n$. By the first part there are $\psi_k\in\mathcal D$ with
$\norm{\psi_k-\psi}_q\to0$. Then $P_n\psi_k\in\mathcal D_n$ and, since $P_n\psi=\psi$,
$$
\norm{P_n\psi_k-\psi}_q=\norm{P_n(\psi_k-\psi)}_q\le\norm{\psi_k-\psi}_q\to0 .
$$
Hence $\mathcal D_n$ is a form core for $q_\hb|_{\Q\cap\Hil_n}$.
\end{proof}

The next result compares the lowest energies $E_n$ in the sectors $\Hil_n$ with
the ground state energy $E_0$.

\begin{lemma}\label{lem:shift}
Let $n\in\Z$ and $\psi\in\Q\cap\Hil_n$, and write
$(\psi/r)(x):=\psi(x)/|x|$ for $x\neq0$. Then $\psi/r\in L^2$ if $n\ne0$,
and $S_n\psi:=e^{-in\varphi}\psi\in\Q\cap\Hil_0$ with
\begin{equation}\label{eq:shift}
  q_\hb(S_n\psi)=q_\hb(\psi)-\frac{\hb^2n^2}{2m}\norm{\psi/r}^2\ \le\ q_\hb(\psi),
\end{equation}
where the last term is absent for $n=0$. Consequently $E_n\ge E_0$ for all $n$.
\end{lemma}

\begin{proof}
For $n=0$ there is nothing to prove, since $S_0$ is the identity. 

Let $n\neq0$. For $\psi\in\mathcal D_n$ we have $\psi=R(r)e^{in\varphi}$ with
$R\in C_c^\infty((0,\infty))$, so $S_n\psi=R(r)$ is smooth with compact
support in $\R^2\setminus\{0\}$, and in particular $S_n\psi\in\mathcal D_0=\mathcal{D}\cap\mathcal{H}_0\subset\Q$ (see Lemma  \ref{lem:core}),
and $\psi/r\in L^2$. 

Moreover, every $\psi\in\mathcal D_n$ is of the form $\psi=R(r)e^{in\varphi}$ with
$R\in C_c^\infty((0,\infty))$, and satisfies
\begin{equation}\label{eq:gradpolar}
  |\nabla\psi|^2=|R'(r)|^2+\frac{n^2}{r^2}|R(r)|^2 .
\end{equation}
Applying \eqref{eq:gradpolar} also to $S_n\psi=R(r)\in\mathcal D_0$, i.e.\ with $n=0$, gives
$|\nabla S_n\psi|^2=|R'(r)|^2$, and clearly $|S_n\psi|=|\psi|=|R(r)|$. Hence the potential terms of $q_\hb(\psi)$ and
$q_\hb(S_n\psi)$ coincide, and
$$
q_\hb(\psi)-q_\hb(S_n\psi)
=\frac{\hb^2}{2m}\int_{\R^2}\frac{n^2}{r^2}|R(r)|^2dx
=\frac{\hb^2n^2}{2m}\norm{\psi/r}^2 ,
$$
which is \eqref{eq:shift}, and the inequality follows since the last term is
nonnegative.

For general $\psi\in\Q\cap\Hil_n$, choose $\psi_k\in\mathcal D_n$ with $\psi_k\to\psi$ in
form norm (see Lemma \ref{lem:core}), and put $f:=\psi_k-\psi_l\in\mathcal D_n$.
By the computation above, $S_n\psi_k\in\mathcal D_0$ for all $k$, and since $S_n$ is unitary on $L^2$ and by \eqref{eq:shift},
$$
\norm{S_nf}_q^2=\norm{S_nf}^2+q_\hb(S_nf)\le\norm f^2+q_\hb(f)=\norm f_q^2,
\qquad
\frac{\hb^2n^2}{2m}\Big\|\frac fr\Big\|^2\le q_\hb(f)\le\norm f_q^2 .
$$
Since $(\psi_k)$ is Cauchy in form norm, $\norm f_q\to0$ as $k,l\to\infty$.
Thus $(S_n\psi_k)\subset\mathcal D_0$ is Cauchy in form norm, and it converges in
$L^2$ to $S_n\psi$,  since $\norm{S_n\psi_k-S_n\psi}=\norm{\psi_k-\psi}\to0$, so by definition of the closure $S_n\psi\in\Q$ and
$q_\hb(S_n\psi_k)\to q_\hb(S_n\psi)$. Clearly, $S_n\psi\in\Hil_0$.

Next, $(\psi_k/r)$ is Cauchy in $L^2$ by the second estimate above, and its limit is $\psi/r$. Hence
$\psi/r\in L^2$ and $\norm{\psi_k/r}\to\norm{\psi/r}$. Letting $k\to\infty$ in
\eqref{eq:shift} for $\psi_k$ yields \eqref{eq:shift} for $\psi$.
\\\\
\noindent
In summary, for every $\psi\in\Q\cap\Hil_n$ we have $S_n\psi\in\Q\cap\Hil_0$, $\psi/r\in L^2$
if $n\neq0$, and \eqref{eq:shift} holds.
\\\\
\noindent
Finally, $E_n=q_\hb(\psi^{(n)}_\hb)\ge q_\hb(S_n\psi^{(n)}_\hb)\ge E_0$, where the last inequality follows from the variational characterisation
$E_0=\inf\{q_\hb(\phi):\phi\in\Q\cap\Hil_0,\ \norm{\phi}=1\}$, since $S_n\psi^{(n)}_\hb$ is a unit vector in
$\Q\cap\Hil_0$.
\end{proof}

The following lemma is a variant of the famous Ismagilov, Morgan, Simon (IMS) localization formula, and is further exploited in the proofs occurring in Section \ref{sec:spectral estimaes}.
\begin{lemma}\label{lem:IMS}
Let $\chi,J_1,J_2\in C^\infty(\R^2)$ be real and bounded with bounded
gradients, and $J_1^2+J_2^2=1$. Multiplication by such functions maps $\Q$
into $\Q$.
\begin{enumerate}[label=(\roman*)]
\item[(i)] If $h_\hb\psi=E\psi$, then
$q_\hb(\chi\psi)=E\norm{\chi\psi}^2+\frac{\hb^2}{2m}\norm{|\nabla\chi|\psi}^2$.
\item[(ii)] For $\psi\in\Q$, $q_\hb(\psi)=q_\hb(J_1\psi)+q_\hb(J_2\psi)
-\frac{\hb^2}{2m}\int(|\nabla J_1|^2+|\nabla J_2|^2)|\psi|^2$.
\end{enumerate}
\end{lemma}

\begin{proof}
First, for $f\in C_c^\infty(\R^2)$ we have $\chi f\in C_c^\infty(\R^2)$ and
$$
\norm{\chi f}\le\norm\chi_\infty\norm f, \qquad
\norm{\nabla(\chi f)}\le\norm{\chi}_\infty\norm{\nabla f}+\norm{\nabla\chi}_\infty\norm{f},
$$
and
$$
\int V|\chi f|^2\le\norm{\chi}_\infty^2\int V|f|^2.
$$
Therefore $\norm{\chi f}_q\le C_\chi\norm f_q$ for $f\in C_c^\infty(\R^2)$.  Now let $\psi\in\Q$, and
choose $f_k\in C_c^\infty(\R^2)$, $\norm{\cdot}_q$-Cauchy with $f_k\to\psi$ in $L^2$. Then $(\chi f_k)$
is $\norm{\cdot}_q$-Cauchy with $\chi f_k\to\chi\psi$ in $L^2$, so $\chi\psi\in\Q$ by definition of the closure.
Hence, multiplication by $\chi$ maps $\Q$ into $\Q$.

To prove (i), note that $\psi\in D(h_\hb)\subset\Q$ and, by the first part, $\chi\psi,\chi^2\psi\in\Q$. 
Hence $q_\hb(\chi\psi)$ and $q_\hb(\chi^2\psi,\psi)$ are given by \eqref{eq:form}, which also holds
on $\Q$.
Since $\chi$ is real, we have a.e.
$$
|\nabla(\chi\psi)|^2=\operatorname{Re}\big(\overline{\nabla(\chi^2\psi)}\cdot\nabla\psi\big)
+|\nabla\chi|^2|\psi|^2,\qquad V|\chi\psi|^2=V\overline{\chi^2\psi}\psi .
$$
Using that $q_\hb(\chi^2\psi,\psi)=\ip{\chi^2\psi}{h_\hb\psi}=E\norm{\chi\psi}^2$ which  is real, we obtain by integration
$$
\begin{aligned}
q_\hb(\chi\psi)&=\frac{\hb^2}{2m}\int|\nabla(\chi\psi)|^2+\int V\chi^2|\psi|^2\\[2pt]
&=\frac{\hb^2}{2m}\int\operatorname{Re}\big(\overline{\nabla(\chi^2\psi)}\cdot\nabla\psi\big)+\frac{\hb^2}{2m}\int|\nabla\chi|^2|\psi|^2+\int V\chi^2|\psi|^2
\\&=\operatorname{Re}\Big[\frac{\hb^2}{2m}\int\overline{\nabla(\chi^2\psi)}\cdot\nabla\psi+\int V\overline{\chi^2\psi}\psi\Big]+\frac{\hb^2}{2m}\||\nabla\chi|\psi\|^2
\\&=\operatorname{Re}q_\hb(\chi^2\psi,\psi)+\frac{\hb^2}{2m}\||\nabla\chi|\psi\|^2
\\&=E\|\chi\psi\|^2+\frac{\hb^2}{2m}\||\nabla\chi|\psi\|^2,
\end{aligned}
$$
which is (i).

For (ii), note that $J_i\psi\in\Q$ by the first part. Since $J_i$ is real, we get a.e.
$$
|\nabla(J_i\psi)|^2=J_i^2|\nabla\psi|^2
+2J_i\operatorname{Re}\big(\bar\psi\nabla J_i\cdot\nabla\psi\big)
+|\nabla J_i|^2|\psi|^2 .
$$
Summing over $i=1,2$ and using $\sum_iJ_i^2=1$ and
$\sum_iJ_i\nabla J_i=\frac12\nabla\big(\sum_iJ_i^2\big)=0$, we obtain
$$
\sum_i|\nabla(J_i\psi)|^2=|\nabla\psi|^2+\sum_i|\nabla J_i|^2|\psi|^2 .
$$
As a result,
$$
\begin{aligned}
\sum_iq_\hb(J_i\psi)
&=\sum_i\Big[\frac{\hb^2}{2m}\int|\nabla(J_i\psi)|^2+\int V|J_i\psi|^2\Big]\\
&=\frac{\hb^2}{2m}\int\Big(|\nabla\psi|^2+\sum_i|\nabla J_i|^2|\psi|^2\Big)+\int V|\psi|^2\\
&=q_\hb(\psi)+\frac{\hb^2}{2m}\int\big(|\nabla J_1|^2+|\nabla J_2|^2\big)|\psi|^2,
\end{aligned}
$$
which is (ii).
\end{proof}

\subsection{Husimi measures}\label{sec:Husimi}
Let $G_\hb(y)=(\pi\hb)^{-1}e^{-|y|^2/\hb}$ for $y\in\R^2$. This is a probability density with
$\int|y|^2G_\hb(y)dy=\hb$. We recall some basic facts on the Husimi probability densities which turn out to be useful for the subsequent proofs.

\begin{lemma}\label{lem:husimi}
Let $\psi,\chi\in\Hil$ with $\norm\psi=\norm\chi=1$. The following statements hold true:
\begin{enumerate}
\item[(i)] $\mu_\psi$ is a probability measure, and $\norm{Q^B_\hb(f)}\le\norm f_\infty$ for $f\in L^\infty(\R^4)$.
\item[(ii)] For bounded measurable $g$ on $\R^2$ viewed as a function of the position variable $q$, 
$$\int g(q)\dd\mu_\psi(p,q)=\int(g*G_\hb)(x)|\psi(x)|^2\dd x.$$
\item[(iii)] If $\psi\in H^1(\R^2)$: $\int|p|^2\dd\mu_\psi=\norm{\hb\nabla\psi}^2+\hb$.
\item[(iv)] $|\mu_\psi(f)-\mu_\chi(f)|\le2\norm{f}_\infty\norm{\psi-\chi}$ for bounded measurable $f$ on $\R^4$.
\end{enumerate}
\end{lemma}

\begin{proof}
The fact that $\mu_\psi$ is a probability measure is well known, and follows
from positivity of $Q^B_\hb$, $Q^B_\hb(\mathbf 1_{\R^4})=1_{L^2(\R^2)}$ and $\norm\psi=1$. For a
bounded measurable $f$ and unit vectors $\psi,\phi\in\Hil$, the Cauchy--Schwarz inequality
and $Q^B_\hb(\mathbf 1_{\R^4})=1$, imply 
$$
|\langle\psi, Q^B_\hb(f)\phi\rangle| \le\|f\|_\infty.
$$
Taking the supremum over such unit vectors $\phi$ and $\psi$ yields
$\norm{Q^B_\hb(f)}\le\norm f_\infty$, which proves (i).

To prove (ii), note that we  have\[\ip{\phi^{(p,q)}_\hb}{\psi}=e^{ip\cdot q/2\hb}\int e^{-ip\cdot x/\hb}F_q(x)\dd x,\qquad F_q(x)=(\pi\hb)^{-1/2}e^{-|x-q|^2/2\hb}\psi(x).\] Plancherel's theorem in the form\[\int\Big|\int e^{-ip\cdot x/\hb}F(x)\dd x\Big|^2\frac{\dd p}{(2\pi\hb)^2}=\int|F|^2\]gives\[\int\abs{\ip{\phi^{(p,q)}_\hb}{\psi}}^2\frac{\dd p}{(2\pi\hb)^2}=\int G_\hb(x-q)|\psi(x)|^2\dd x.\] Integrating against $g(q)$ and using Fubini's theorem (\textit{cf}. \cite[Prop. 2.11(a)]{MvdV}) yields (ii).

To see (iii), we proceed as in \cite[Prop. 2.11(b)]{MvdV}. Indeed, with $\hat\psi(k)=(2\pi\hb)^{-1}\int e^{-ik\cdot x/\hb}\psi(x)\dd x$
one computes
$$
\widehat{\phi^{(p,q)}_\hb}(k)=(\pi\hb)^{-1/2}e^{ip\cdot q/2\hb}e^{-ik\cdot q/\hb}
e^{-|k-p|^2/2\hb},\qquad |\widehat{\phi^{(p,q)}_\hb}(k)|^2=G_\hb(k-p).
$$
By Parseval,
$$
\ip{\phi^{(p,q)}_\hb}{\psi}=\ip{\widehat{\phi^{(p,q)}_\hb}}{\hat\psi}
=e^{-ip\cdot q/2\hb}\int e^{ik\cdot q/\hb}\tilde F_p(k)\dd k,\qquad
\tilde F_p(k)=(\pi\hb)^{-1/2}e^{-|k-p|^2/2\hb}\hat\psi(k),
$$
so, by Plancherel's theorem in $q$ exactly as in the proof of (ii),
$$
\int\abs{\ip{\phi^{(p,q)}_\hb}{\psi}}^2\frac{\dd q}{(2\pi\hb)^2}
=\int|\tilde F_p(k)|^2\dd k=\int G_\hb(k-p)|\hat\psi(k)|^2\dd k
=(|\hat\psi|^2*G_\hb)(p).
$$
Substitute $p=k+y$ and then use Tonelli's theorem we get
$$
\int|p|^2\dd\mu_\psi=\iint|k+y|^2|\hat\psi(k)|^2G_\hb(y)\dd k\dd y
=\int|k|^2|\hat\psi(k)|^2\dd k+\int|y|^2G_\hb(y)\dd y ,
$$
where the cross term vanishes because $G_\hb$ is even. Since
$\widehat{\hb\nabla\psi}(k)=ik\hat\psi(k)$ and $\psi\in H^1(\R^2)$, Plancherel
gives $\int|k|^2|\hat\psi|^2\dd k=\norm{\hb\nabla\psi}^2$, and
$\int|y|^2G_\hb=\hb$. This proves (iii).

Finally,  for bounded measurable $f$ we have $\mu_\psi(f)-\mu_\chi(f)=\ip{\psi-\chi}{Q_\hb^B(f)\psi}+\ip{\chi}{Q_\hb^B(f)(\psi-\chi)}$. Applying (i) yields (iv).
\end{proof}

\subsection{Radial reduction near the minima}\label{sec:radial reduction}
\noindent
We reduce the quadratic form, for radial functions supported near the
circle of minima $\{|x|=a\}$, to a one-dimensional problem in the radial deviation
$s=|x|-a$, and compare it with two explicit harmonic oscillators. This is the main tool for
the spectral estimates in Section \ref{sec:spectral}.
\\\\
\noindent
We hereto let $\delta:=a/10$ and $A_\delta=\{x:\ ||x|-a|<\delta\}$, and write also
$V(r)$ for the radial profile of $V$. If $\psi$ is radial, smooth, and has
compact support in $A_\delta$, write $\psi(x)=(2\pi r)^{-1/2}u(r-a)$ with
$u\in C_c^\infty((-\delta,\delta))$. Notice that $r\ge a-\delta>0$ on the
support. Then $\norm{\psi}^2=\int_\R|u|^2\dd s$. With $s=r-a$, an
integration by parts gives
\begin{equation}\label{eq:radial}
  q_\hb(\psi)=\frac{\hb^2}{2m}\int|u'|^2\dd s+\int\Big(V(a+s)-\frac{\hb^2}{8m(a+s)^2}\Big)|u(s)|^2\dd s .
\end{equation}
Indeed, since $\psi$ is radial, $|\nabla\psi|=|\partial_r\psi|$, and in polar
coordinates
$$
\norm{\nabla\psi}^2=\int_0^{2\pi}\!\!\int_0^\infty|\partial_r\psi|^2rdrd\varphi
=\int_0^\infty 2\pi r|\partial_r\psi|^2dr .
$$
From $\psi=(2\pi)^{-1/2}r^{-1/2}u(r-a)$ we get
$\partial_r\psi=(2\pi)^{-1/2}\big(r^{-1/2}u'-\tfrac12r^{-3/2}u\big)$, hence
$$
2\pi r|\partial_r\psi|^2=|u'|^2-\frac{\operatorname{Re}(\bar uu')}{r}+\frac{|u|^2}{4r^2},
$$
where $u$ and $u'$ are evaluated at $s=r-a$. Since
$\operatorname{Re}(\bar uu')=\frac12(|u|^2)'$ and $u$ has compact support in
$(-\delta,\delta)$, integration by parts (with $r=a+s$, $dr=ds$) gives
$$
-\int\frac{\operatorname{Re}(\bar uu')}{a+s}ds
=-\frac12\int\frac{(|u|^2)'}{a+s}ds
=-\frac12\int\frac{|u|^2}{(a+s)^2}ds ,
$$
the boundary terms vanishing. Therefore
$$
\norm{\nabla\psi}^2=\int|u'|^2ds-\frac14\int\frac{|u|^2}{(a+s)^2}ds .
$$
Similarly,
$$\int V|\psi|^2dx=\int_0^\infty 2\pi rV(r)(2\pi r)^{-1}|u(r-a)|^2dr
=\int V(a+s)|u(s)|^2ds.$$
 Multiplying the first identity by
$\frac{\hb^2}{2m}$ and adding the second gives \eqref{eq:radial}.

Since $V(r)=\frac\lambda4(r-a)^2(r+a)^2$, we have
$V(a+s)=\frac\lambda4s^2(2a+s)^2$, and for $|s|\le\delta$,
$0<2a-\delta\le2a+s\le2a+\delta$. Hence
\begin{equation}\label{eq:harmcomp}
  k_-s^2\le V(a+s)\le k_+s^2,\qquad k_\pm:=\tfrac{\lambda}{4}(2a\pm\delta)^2 .
\end{equation}
Let 
$$
K_\pm=-\frac{\hb^2}{2m}\frac{\dd^2}{\dd s^2}+k_\pm s^2 \qquad \text{on}\qquad L^2(\R),
$$
 i.e. the standard self-adjoint harmonic oscillators. These have  frequencies
$$\omega_\pm=\sqrt{2k_\pm/m}=\omega(1\pm\frac{\delta}{2a})=\omega(1\pm\frac1{20}),
$$
and eigenvalues $\hb\omega_\pm(j+\frac12)$, $j\in\N_0$, and normalised ground
states 
$$
\gamma_\pm(s)=(m\omega_\pm/\pi\hb)^{1/4}e^{-m\omega_\pm s^2/2\hb}.
$$
Since $K_-=\sum_{j\ge0}\hb\omega_-(j+\frac12)\Pi_j$ with $\Pi_j$
the projection onto the $j$-th eigenvector and $\Pi_0=|\gamma_-\rangle\langle\gamma_-|$,
\begin{equation}\label{eq:oscbound}
  K_-\ \ge\ \tfrac32\hb\omega_-(1-\Pi_0)+\tfrac12\hb\omega_-\Pi_0
  \ =\ \tfrac32\hb\omega_- - \hb\omega_-|\gamma_-\rangle\langle\gamma_-|,
\end{equation}
in the sense of quadratic forms.
Moreover, $\gamma_\pm^2$ is the centred Gaussian density with variance
$\sigma_\pm^2=\hb/(2m\omega_\pm)$. By symmetry, the inequality
$s^2\ge t^2+(s-t)^2$ for $s\ge t\ge0$, and the substitution $y=s-t$,
\begin{align}\label{gaussian1}
\int_{|s|\ge t}\gamma_\pm^2ds
=2\int_t^\infty\gamma_\pm^2ds
\le 2e^{-t^2/2\sigma_\pm^2}\int_0^\infty\gamma_\pm^2(y)dy
= e^{-m\omega_\pm t^2/\hb}
\le 2e^{-m\omega_\pm t^2/\hb},
\end{align}
which will be used with $t=\delta/2$.

\section{Spectral estimates and semi-classical approximation}\label{sec:spectral}

We first derive useful spectral estimates in $\S$\ref{sec:spectral estimaes}  which are then exploited  in $\S$\ref{sec:approx} to prove a semi-classical approximation of suitable Husimi measures.

\subsection{Spectral estimates}\label{sec:spectral estimaes}
Proposition \ref{prop:gap} shows that, in the rotation-invariant sector
$\Hil_0$, the ground-state energy satisfies $E_0\le\hb\omega$ and is separated
from the rest of the spectrum by a gap $g_\hb=E_0'-E_0\ge\frac12\hb\omega$. Moreover, $E_0$ is simple, since the second eigenvalue of $h_\hb|_{\Hil_0}$, counted with
multiplicity and given by the min--max principle, exceeds $E_0$. Lemma \ref{lem:energy} shows that the tower
energies satisfy $E_n-E_0=O(\hb^2(n^2+\hb))$ and that the ground state concentrates near the circle of minima, in the sense
that $\norm{(|x|-a)\psi^{(0)}_\hb}=O(\sqrt\hb)$. Combining the gap
with this energy bound, Lemma \ref{lem:overlap} shows that each tower state
$\psi^{(n)}_\hb$ equals $e^{in\varphi}\psi^{(0)}_\hb$ up to an error
$O(\sqrt{\hb(n^2+\hb)})$ in $L^2$- norm.
\begin{proposition}\label{prop:gap}
There are $\hb_0,C>0$ such that for $\hb\in(0,\hb_0]$:
\begin{enumerate}[label=(\roman*)]
\item $E_0\le\frac12\hb\omega_+ + \hb^2\le\hb\omega$;
\item $E_0'\ge\frac32\hb\omega_- - C\hb^2$;
\item $g_\hb:=E_0'-E_0\ge\frac12\hb\omega$.
\end{enumerate}
In particular $E_0$ is a simple eigenvalue of $h_\hb|_{\Hil_0}$.
\end{proposition}

\begin{proof}
In order to prove the result we use the notations introduced in
\S\ref{sec:radial reduction}.
\\\\
\noindent
(i)   Choose $J\in C_c^\infty((-\delta,\delta))$ with $0\le J\le1$ and $J=1$ on $[-\delta/2,\delta/2]$. Let $u=J\gamma_+$ and $\psi_t(x)=(2\pi r)^{-1/2}u(r-a)$. Then $\psi_t$ is radial and smooth with compact support in $A_\delta$, so that
$\psi_t\in\mathcal D\cap\Hil_0$. Moreover, $\norm{\psi_t}^2=\norm{J\gamma_+}^2$.
Consider \eqref{eq:radial}, leave out the nonpositive term $-\hb^2/8mr^2$ and use \eqref{eq:harmcomp} to estimate
$$
q_\hb(\psi_t)\le\ip{u}{K_+u}=\tfrac12\hb\omega_+\norm{J\gamma_+}^2+\tfrac{\hb^2}{2m}\norm{J'\gamma_+}^2 .
$$
This equality is the one-dimensional version of Lemma \ref{lem:IMS}(i) for the eigenvector $\gamma_+$ of $K_+$. On account of \eqref{gaussian1},  $\tau:=\int_{|s|\ge\delta/2}\gamma_+^2\le2e^{-m\omega_+\delta^2/4\hb}$, and we have
$$\norm{J\gamma_+}^2=\int J^2\gamma_+^2ds\ \ge\ \int_{|s|\le\delta/2}\gamma_+^2ds=1-\int_{|s|>\delta/2}\gamma_+^2ds\ \ge\ 1-\tau,
$$
and
$$\norm{J'\gamma_+}^2=\int_{|s|\ge\delta/2}|J'|^2\gamma_+^2ds\ \le\ \norm{J'}_\infty^2\int_{|s|\ge\delta/2}\gamma_+^2ds=\norm{J'}_\infty^2\tau.
$$
It follows that 
$$E_0\le \frac{q_\hb(\psi_t)}{\norm{\psi_t}^2}\le\frac12\hb\omega_++\frac{\hb^2\norm{J'}_\infty^2\tau}{2m(1-\tau)}\leq\frac12\hb\omega_++\hb^2, \qquad (\hb\to 0),
$$
using that $\tau=O(e^{-c/\hb})$ as $\hb\to 0$. Finally $\frac12\omega_++\hb\le\omega$ for $\hb$ small enough, yielding the second inequality.

(ii) Let $\vartheta\in C_c^\infty((-\delta,\delta))$ with $0\le\vartheta\le1$
and $\vartheta=1$ on $[-\delta/2,\delta/2]$, and put
$J_1(x)=\cos\big(\tfrac\pi2(1-\vartheta(|x|-a))\big)$,
$J_2(x)=\sin\big(\tfrac\pi2(1-\vartheta(|x|-a))\big)$. Then $J_1^2+J_2^2=1$,
$J_1$ has compact support in $A_\delta$, $J_1=1$ on
$\{||x|-a|\le\delta/2\}$, both are smooth on $\R^2$ ($J_2=1$ near the
origin, $J_1=0$ near the origin), and $\mathcal J:=|\nabla J_1|^2+|\nabla J_2|^2\le C_\delta\equiv\frac{\pi^2}{4}\norm{\vartheta'}_\infty^2$. Since
$\mathcal D_0$ is a form core for $q_\hb|_{\Q\cap\Hil_0}$
(Lemma \ref{lem:core}), it suffices to prove
\begin{equation}\label{eq:lowerform}
  q_\hb(\psi)\ \ge\ \big(\tfrac32\hb\omega_- - C\hb^2\big)\norm{\psi}^2
  -\hb\omega_-\abs{\ip{\Phi}{\psi}}^2\qquad(\psi\in\mathcal D_0)
\end{equation}
for some $\Phi\in\Hil_0$ independent of $\psi$, and $C$ independent of $\hb$. Indeed, by the min--max principle  \cite[Thm. XIII.2]{RSIV}, the eigenvalues of
$h_\hb|_{\Hil_0}$ (counted with multiplicity), are the min--max values: the first is $E_0$, and the
second is $\inf_{L}\max_{\psi\in L,\norm\psi=1}q_\hb(\psi)$ over two-dimensional subspaces
$L\subset \Q\cap \mathcal H_0$. Since $\mathcal D_0$ is dense in
$\Q\cap\mathcal H_0$ in the form norm (Lemma \ref{lem:core}), a basis of any
such $L$ can be approximated by elements of $\mathcal D_0$, so it suffices to
consider $L\subset\mathcal D_0$.  Since $\dim L=2$, each such $L\subset\mathcal D_0$ contains a unit vector
$\psi$ orthogonal to $\Phi$, which by \eqref{eq:lowerform} satisfies
$q_\hb(\psi)\ge\frac32\hb\omega_--C\hb^2$. Hence, the second min--max value is
at least $\frac32\hb\omega_--C\hb^2$. Combined with (i), this exceeds $E_0$
for small $\hb$. As a result, $E_0$ is simple, and the second min--max value
is nothing but the second eigenvalue, which is $E_0'$.

By Lemma \ref{lem:IMS}(ii), 
\begin{align}\label{three parts}
q_\hb(\psi)=q_\hb(J_1\psi)+q_\hb(J_2\psi)-\frac{\hb^2}{2m}\int \mathcal J|\psi|^2.
\end{align}
We now estimate these three parts separately from below in such a manner that the validity of \eqref{eq:lowerform} can be deduced.

For $q_\hb(J_2\psi)$: since $\vartheta=1$ on $[-\delta/2,\delta/2]$, we have
$J_2=\sin(0)=0$ on $\{||x|-a|\le\delta/2\}$, so $J_2\psi$ is supported in
$\{||x|-a|\ge\delta/2\}$. On this set $V\ge v$, where
$$
v:=\min\{V(r):\ r\ge0,\ |r-a|\ge\delta/2\}=V(a-\delta/2)>0,
$$
the last equality follows from the fact that  $V$ is decreasing on $[0,a]$, increasing on $[a,\infty)$, and $V(a-\delta/2)<V(a+\delta/2)$.
 Since also
$\norm{\nabla(J_2\psi)}^2\ge0$, it follows that
$$
q_\hb(J_2\psi)\ \ge\ \int_{\R^2}V|J_2\psi|^2\dd x\ \ge\ v\norm{J_2\psi}^2 .
$$

For $q_\hb(J_1\psi)$: since $\psi\in\mathcal D_0$ is radial and smooth with
compact support in $\R^2\setminus\{0\}$, and $J_1$ is radial and smooth with
compact support in $A_\delta$, the function $J_1\psi$ is radial, smooth and
has compact support in $A_\delta$. Hence we can write
$J_1\psi=(2\pi r)^{-1/2}u(r-a)$ with $u\in C_c^\infty((-\delta,\delta))$, and
$\norm{u}=\norm{J_1\psi}$. By \eqref{eq:radial},
$$
q_\hb(J_1\psi)=\frac{\hb^2}{2m}\int|u'|^2\dd s+\int V(a+s)|u(s)|^2\dd s
-\int\frac{\hb^2}{8m(a+s)^2}|u(s)|^2\dd s .
$$
Since $u$ is supported in $|s|<\delta$, \eqref{eq:harmcomp} gives
$V(a+s)\ge k_-s^2$ there, so the sum of the first two terms is at least
$\ip{u}{K_-u}$. Moreover $a+s=r\ge a-\delta\ge a/2$ on the support of $u$, so
$\frac{\hb^2}{8m(a+s)^2}\le\frac{\hb^2}{2ma^2}$. By \eqref{eq:oscbound} and using that $\|u\|=\|J_1\psi\|$,
$$
q_\hb(J_1\psi)\ \ge\ \ip{u}{K_-u}-\frac{\hb^2}{2ma^2}\norm{u}^2
\ \ge\ \Big(\tfrac32\hb\omega_--\frac{\hb^2}{2ma^2}\Big)\norm{J_1\psi}^2
-\hb\omega_-\abs{\ip{\gamma_-}{u}}^2 .
$$

For $\int \mathcal J|\psi|^2$: Clearly $-\frac{\hb^2}{2m}\int \mathcal J |\psi|^2\ge -\frac{\hb^2}{2m}C_\delta\norm{\psi}^2$.
\\\\
\noindent
Finally, set
$$
\Phi(x):=(2\pi r)^{-1/2}J_1(x)\gamma_-(r-a).
$$
 Then $\Phi$ is radial with  $\norm{\Phi}^2=\int J_1^2\gamma_-^2\dd s\le1<\infty$, so $\Phi\in\Hil_0$,
and $\Phi$ does not depend on $\psi$. Since $\gamma_-$ is real and
$u(r-a)=(2\pi r)^{1/2}J_1\psi$, we find
\begin{align*}
\ip{\Phi}{\psi}&=\int_0^{2\pi}\!\!\int_0^\infty(2\pi r)^{-1/2}J_1\gamma_-(r-a)
\psi r\dd r\dd\varphi\\&=\int_0^\infty\gamma_-(r-a)(2\pi r)^{1/2}J_1\psi\dd r
=\ip{\gamma_-}{u} .
\end{align*}
We  are finally in a position to combine the three estimates and prove \eqref{eq:lowerform}. For $\hb\le 2v/(3\omega_-)$ we have
$v\ge\frac32\hb\omega_-$, so the first lower bound further reduces to
$$
q_\hb(J_2\psi)\ \ge\ \tfrac32\hb\omega_-\norm{J_2\psi}^2 .
$$
For  the second term, we use the estimate $\norm{J_1\psi}\le\norm{\psi}$  and obtain
$$
q_\hb(J_1\psi)\ \ge\ \tfrac32\hb\omega_-\norm{J_1\psi}^2
-\frac{\hb^2}{2ma^2}\norm{\psi}^2-\hb\omega_-\abs{\ip{\Phi}{\psi}}^2 .
$$
 Inserting these three
bounds into \eqref{three parts}
and using $\norm{J_1\psi}^2+\norm{J_2\psi}^2=\int(J_1^2+J_2^2)|\psi|^2=\norm{\psi}^2$,
we get
$$
q_\hb(\psi)\ \ge\ \tfrac32\hb\omega_-\norm{\psi}^2
-\frac{\hb^2}{2ma^2}\norm{\psi}^2-\frac{\hb^2C_\delta}{2m}\norm{\psi}^2
-\hb\omega_-\abs{\ip{\Phi}{\psi}}^2 ,
$$
which is \eqref{eq:lowerform} with $C=(C_\delta+a^{-2})/2m$.

(iii) From (i) and (ii), 
$$g_\hb\ge\frac\hb2(3\omega_--\omega_+)-(C+1)\hb^2=\frac{9}{10}\hb\omega-(C+1)\hb^2\ge\frac12\hb\omega
$$ for small $\hb$.
\end{proof}

\begin{lemma}\label{lem:energy}
For $\hb\in(0,\hb_0]$ and all $n\in\Z$:
\begin{enumerate}[label=(\roman*)]
\item $0\le E_n-E_0\le C_1\hb^2(n^2+\hb)$;
\item $\int(|x|-a)^2|\psi^{(0)}_\hb|^2\dd x\le\frac{4E_0}{\lambda a^2}\le\frac{4\omega}{\lambda a^2}\hb$.
\end{enumerate}
\end{lemma}

\begin{proof}
(ii) Since $(r+a)^2\ge a^2$, we have $V\ge\frac{\lambda a^2}{4}(r-a)^2$, i.e. $(r-a)^2\le\frac{4}{\lambda a^2}V$. Also $\int V|\psi^{(0)}_\hb|^2\le q_\hb(\psi^{(0)}_\hb)=E_0$. Now use Proposition \ref{prop:gap}(i).
\\\\
\noindent
(i) The lower bound is Lemma \ref{lem:shift}. For the upper bound, let $\chi$
be smooth and radial with $0\le\chi\le1$, $\chi=0$ on $\{r\le a/4\}$ and
$\chi=1$ on $\{r\ge a/2\}$. Put $\phi_n=\chi\psi^{(0)}_\hb e^{in\varphi}$.

Since $\chi=0$ near the origin, the function
$\mathbb R^2\ni x\mapsto\chi(x)e^{in\varphi(x)}$, extended by zero at the origin,
is smooth and bounded. Its gradient is bounded as well, since $\nabla\chi$ is
supported in $\{a/4\le|x|\le a/2\}$ and $|\nabla e^{in\varphi}|=|n|/r\le4|n|/a$ on
$\operatorname{supp}\chi$. Hence $\phi_n\in\Q$ by the proof of the first part of
Lemma \ref{lem:IMS} (which also applies to the complex-valued function
$\chi e^{in\varphi}$). Moreover, since $\chi\psi^{(0)}_\hb$ is radial it follows that
$\phi_n\in\Hil_n$, and $\norm{\phi_n}=\norm{\chi\psi^{(0)}_\hb}$.

Writing $f:=\chi\psi^{(0)}_\hb$, we have
$\nabla\phi_n=e^{in\varphi}\big(\nabla f+inf\nabla\varphi\big)$. Since $f$ is
radial, $\nabla f$ is pointwise orthogonal to
$\nabla\varphi=r^{-1}e_{\varphi+\pi/2}$, so the cross term involving the scalar
product vanishes and
$|\nabla\phi_n|^2=|\nabla f|^2+n^2r^{-2}|f|^2$. As also $|\phi_n|=|f|$, we obtain
\begin{align*}
q_\hb(\phi_n)&=\frac{\hb^2}{2m}\int\Big(|\nabla f|^2+\frac{n^2}{r^2}|f|^2\Big)dx+\int V|f|^2dx\\&=\frac{\hb^2}{2m}\int|\nabla f|^2+\int V|f|^2+\frac{\hb^2n^2}{2m}\int\frac{|f|^2}{r^2}dx\\&=q_\hb(f)+\frac{\hb^2n^2}{2m}\|r^{-1}f\|^2 .
\end{align*}
Since $h_\hb$ is reduced by $\Hil_0$, $\psi^{(0)}_\hb$ is an eigenvector of
$h_\hb$ with eigenvalue $E_0$, and Lemma \ref{lem:IMS}(i) then gives
$q_\hb(f)=E_0\norm{\chi\psi^{(0)}_\hb}^2+\frac{\hb^2}{2m}\norm{|\nabla\chi|\psi^{(0)}_\hb}^2$.
Hence
\begin{align}\label{eq;var}
q_\hb(\phi_n)=E_0\norm{\chi\psi^{(0)}_\hb}^2+\frac{\hb^2}{2m}\norm{|\nabla\chi|\psi^{(0)}_\hb}^2+\frac{\hb^2n^2}{2m}\norm{r^{-1}\chi\psi^{(0)}_\hb}^2 .
\end{align}
We bound the terms as follows.

On $\operatorname{supp}\chi\subset\{r\ge a/4\}$ we have $r^{-2}\le16/a^2$,
so
$$
\norm{r^{-1}\chi\psi^{(0)}_\hb}^2=\int_{\{r\ge a/4\}}\frac{|\chi\psi^{(0)}_\hb|^2}{r^2}\dd x\le\frac{16}{a^2}\int_{\R^2}|\chi\psi^{(0)}_\hb|^2\dd x=\frac{16}{a^2}\norm{\chi\psi^{(0)}_\hb}^2.
$$

Let $v':=V(a/2)>0$. Since $V'(r)=\lambda r(r^2-a^2)\le0$ on $[0,a]$, $V$
is decreasing there, so $V(r)\ge v'$ on $\{r\le a/2\}$. As the kinetic term in
$q_\hb$ is nonnegative,
$$
\int_{r\le a/2}|\psi^{(0)}_\hb|^2\dd x\le\frac1{v'}\int V|\psi^{(0)}_\hb|^2\dd x
\le\frac{q_\hb(\psi^{(0)}_\hb)}{v'}=\frac{E_0}{v'} .
$$
Since $\nabla\chi$ is supported in $\{a/4\le r\le a/2\}$ and
$|\nabla\chi|=|\chi'(r)|$, this gives
$$
\norm{|\nabla\chi|\psi^{(0)}_\hb}^2
=\int_{\{a/4\le r\le a/2\}}|\chi'|^2|\psi^{(0)}_\hb|^2\dd x
\le\norm{\chi'}_\infty^2\int_{\{r\le a/2\}}|\psi^{(0)}_\hb|^2\dd x
\le\norm{\chi'}_\infty^2\frac{E_0}{v'}.
$$
Since
$\chi=1$ on $\{r\ge a/2\}$, it also gives
$$
\norm{\chi\psi^{(0)}_\hb}^2\ge\int_{r\ge a/2}|\psi^{(0)}_\hb|^2\dd x\ge1-E_0/v'\ge\frac12,
$$
where the last step uses $E_0\le\hb\omega\le v'/2$ (\textit{cf.} Proposition \ref{prop:gap}(i)), which holds for sufficiently small
$\hb_0$.

Therefore, since $\phi_n\in\Q\cap\Hil_n$, the variational principle for $h_\hb|_{\mathcal H_n}$ and \eqref{eq;var} give 
$$
E_n\le\frac{q_\hb(\phi_n)}{\norm{\phi_n}^2}
=E_0+\frac{\hb^2}{2m}\frac{\norm{|\nabla\chi|\psi^{(0)}_\hb}^2}{\norm{\chi\psi^{(0)}_\hb}^2}
+\frac{\hb^2n^2}{2m}\frac{\norm{r^{-1}\chi\psi^{(0)}_\hb}^2}{\norm{\chi\psi^{(0)}_\hb}^2}
\le E_0+\frac{\hb^2\norm{\chi'}_\infty^2}{m v'}E_0+\frac{8\hb^2n^2}{ma^2}.
$$
Finally, $E_0\le\hb\omega$ (\textit{cf.} Proposition \ref{prop:gap}(i)) gives
$$
E_n-E_0\le\frac{\omega\norm{\chi'}_\infty^2}{mv'}\hb^3+\frac{8}{ma^2}\hb^2n^2
\le C_1\hb^2(n^2+\hb),\qquad
C_1:=\max\Big\{\frac{\omega\norm{\chi'}_\infty^2}{mv'},\frac{8}{ma^2}\Big\},
$$
proving (i).
\end{proof}

\begin{lemma}\label{lem:overlap}
Under the choice of phase defined by \eqref{eq:phase}, for $\hb\in(0,\hb_0]$ and all $n\in\Z$,
$$
\norm{\psi^{(n)}_\hb-e^{in\varphi}\psi^{(0)}_\hb}^2\ \le\ \frac{4C_1}{\omega}\hb(n^2+\hb).
$$
\end{lemma}

\begin{proof}
Since $\psi^{(n)}_\hb\in \Q\cap \Hil_n$,  Lemma \ref{lem:shift} shows that $\xi_n:=S_n\psi^{(n)}_\hb=e^{-in\varphi}\psi^{(n)}_\hb\in \Q\cap\Hil_0$ with $q_\hb(\xi_n)\le q_\hb(\psi^{(n)}_\hb)=\langle\psi^{(n)}_\hb,h_\hb\psi^{(n)}_\hb\rangle=E_n$.  Since $q_\hb(\xi)=\norm{h_\hb^{1/2}\xi}^2$ for $\xi\in\Q$ (see Section \ref{sec:setting}), the
spectral theorem for $h_\hb|_{\Hil_0}$, whose lowest eigenvalue $E_0$ is simple with eigenvector
$\psi^{(0)}_\hb$ and whose next eigenvalue is $E_0'$ (Proposition \ref{prop:gap}), gives
$$
E_n\ge q_\hb(\xi_n)\ge E_0\abs{\ip{\psi^{(0)}_\hb}{\xi_n}}^2
+E_0'\big(1-\abs{\ip{\psi^{(0)}_\hb}{\xi_n}}^2\big)
=E_0+g_\hb\big(1-\abs{\ip{\psi^{(0)}_\hb}{\xi_n}}^2\big).
$$
On account of the phase convention fixed by \eqref{eq:phase}, $\beta_n=\langle\psi^{(0)}_\hb,\xi_n\rangle\in [0,1]$, and the previous inequality can be rearranged as
$$
1-\beta_n^2\le(E_n-E_0)/g_\hb.
$$
Since $S_n$ is unitary, 
$$
\norm{\psi^{(n)}_\hb-e^{in\varphi}\psi^{(0)}_\hb}^2
=\norm{S_n\psi^{(n)}_\hb-S_n e^{in\varphi}\psi^{(0)}_\hb}^2
=\norm{\xi_n-\psi^{(0)}_\hb}^2=2(1-\beta_n)\le2(1-\beta_n^2).
$$
Finally use Lemma \ref{lem:energy}(i) and Proposition \ref{prop:gap}(iii) to conclude.
\end{proof}

\subsection{An approximation result}\label{sec:approx}
The previous ingredients allow for a semi-classical approximation of the Husimi measures. To this end, we need to introduce more data.
For $c=(c_n)\in\ell^2(\Z)$ with $\norm{c}_{\ell^2}=1$ set
$$
\psi_{\hb,c}=\sum_nc_n\psi^{(n)}_\hb,\qquad \Theta_c(\varphi)=\sum_nc_ne^{in\varphi},\qquad \rho_c=\frac{|\Theta_c|^2}{2\pi},\qquad \eta_\hb(c)=\hb\sum_n(1+n^2)|c_n|^2.
$$
Notice that the first  series converges in $L^2(\R^2)$ as the $\psi^{(n)}_\hb$ are
orthonormal, and the second in $L^2(0,2\pi)$ since $c=(c_n)\in\ell^2(\Z)$. Moreover, on account of Parseval's identity,
$$
\int_0^{2\pi}\rho_c\dd\varphi=\sum_n|c_n|^2=1,
$$ so $\rho_c$ is a probability
density on $[0,2\pi)$. Define then the probability measure $\nu_c$ on $\R^4$ by
$$
\nu_c(f):=\int_0^{2\pi}f(0,a\eph)\rho_c(\varphi)\dd\varphi
$$
for bounded measurable $f$ on $\R^4$. That is, $\nu_c$ is the image of
$\rho_c\dd\varphi$ under the map $\iota:[0,2\pi)\to\R^4$,
$\iota(\varphi)=(0,a\eph)$. It is supported on the circle of classical minima
$\{(p,q):p=0,\ |q|=a\}$.

\begin{theorem}\label{thm:key}
Assume the phase convention defined by Eq. \eqref{eq:phase}. For every $f\in C_0(\R^4)$ there is a function $\epsilon_f:(0,\hb_0]\times[0,\infty)\to[0,\infty)$ with $\epsilon_f(\hb,\eta)\to0$ as $(\hb,\eta)\to(0,0)$, such that for all unit $c\in\ell^2(\Z)$ with $\eta_\hb(c)<\infty$,
$$
\big|\mu_{\psi_{\hb,c}}(f)-\nu_c(f)\big|\le\epsilon_f\big(\hb,\eta_\hb(c)\big).
$$
\end{theorem}

\begin{proof}
Fix $f$, write $\psi=\psi_{\hb,c}$, $\eta=\eta_\hb(c)$, and let
$F=f(p=0,\cdot)\in C_0(\R^2)$. Since $f$ and $F$ are uniformly continuous, their
moduli of continuity $\mathsf m_f(t)=\sup_{|z-z'|\le t}|f(z)-f(z')|$ and
$\mathsf m_F$ (defined in an analogous manner) are nondecreasing, bounded by $2\norm f_\infty$,
and tend to $0$ as $t\to0$.  Recall that $\norm\psi=1$, as the $\psi^{(n)}_\hb$ are orthonormal and $\norm{c}_{\ell^2}=1$.
\\\\
Let now  $\chi:=\sum_nc_ne^{in\varphi}\psi^{(0)}_\hb=\Theta_c(\varphi)\psi^{(0)}_\hb(x)$. The summands of the difference $\chi-\psi$ lie in mutually orthogonal sectors, so by Pythagoras Theorem and Lemma \ref{lem:overlap}, for $\hb\le\hb_0\leq 1$ we obtain
\begin{equation}\label{eq:step1}
\norm{\psi-\chi}^2=\sum_n|c_n|^2\norm{\psi^{(n)}_\hb-e^{in\varphi}\psi^{(0)}_\hb}^2\le\frac{4C_1}{\omega}\hb\sum_n|c_n|^2(n^2+\hb)\le C_2\eta ,\qquad C_2:=\frac{4C_1}{\omega}.
\end{equation}
Writing $\psi^{(0)}_\hb=R_0(r)/\sqrt{2\pi}$, we have $|\chi|^2=\rho_c(\varphi)|R_0(r)|^2$.
 Hence, in polar coordinates,
\begin{equation}\label{eq:chifact}
\int_{\R^2}g|\chi|^2\dd x=\int_0^\infty\!\!\int_0^{2\pi}g(r\eph)\rho_c(\varphi)\dd\varphi
|R_0(r)|^2r\dd r,
\end{equation}
for bounded measurable $g$. Since $1=\int|\psi^{(0)}_\hb|^2dx=\int_0^{2\pi}\!\!\int_0^\infty\frac{|R_0|^2}{2\pi}rdrd\varphi=\int_0^\infty|R_0|^2rdr$, taking
$g\equiv1$ in \eqref{eq:chifact} gives 
$$
\|\chi\|^2=\int_0^{2\pi}\int_0^\infty\rho_c(\varphi)|R_0(r)|^2rdrd\varphi=\int_0^{2\pi}\rho_cd\varphi \int_0^\infty|R_0|^2rdr=1.
$$
Since
$h_\hb^{1/2}\psi^{(n)}_\hb=E_n^{1/2}\psi^{(n)}_\hb$ the truncations $\psi_N:=\sum_{|n|\le N}c_n\psi^{(n)}_\hb$ lie in
$D(h_\hb^{1/2})$ with $h_\hb^{1/2}\psi_N=\sum_{|n|\le N}c_nE_n^{1/2}\psi^{(n)}_\hb$,
and by orthonormality we obtain  $\psi_N\to\psi$ in $L^2$. If $\sum_n|c_n|^2E_n<\infty$, then by
orthonormality $(h_\hb^{1/2}\psi_N)_N$ is Cauchy in $L^2$. Since $h_\hb^{1/2}$ is
closed, it follows that $\psi\in D(h_\hb^{1/2})=\Q$ with
$h_\hb^{1/2}\psi=\sum_nc_nE_n^{1/2}\psi^{(n)}_\hb$, hence
$q_\hb(\psi)=\|h_\hb^{1/2}\psi\|^2=\sum_n|c_n|^2E_n$.
 By
Lemma \ref{lem:energy}(i) and for $\hb\le \hb_0\leq 1$,
$$
\sum_n|c_n|^2E_n\le E_0+C_1\hb^2\sum_n|c_n|^2(n^2+\hb)\le E_0+C_1\hb\eta,
$$
which is finite because $\eta<\infty$ by hypothesis. Hence $\psi\in\Q$ and, since $V\ge0$, $E_0\le\hb\omega$ (Proposition \ref{prop:gap} part (i)) and $\hb\leq \hb_0\le1$,
$$
\norm{\hb\nabla\psi}^2\le2m q_\hb(\psi)\le 2m\Big(\hb\omega+C_1\hb \eta \Big)
\le C_3(\hb+\eta),\qquad C_3:=2m\max\{\omega,C_1\}.
$$
By Lemma \ref{lem:husimi} (iii), 
\begin{align}\label{husimis}
\int|p|^2\dd\mu_\psi=\norm{\hb\nabla\psi}^2+\hb\le C_3(\hb+\eta)+\hb.
\end{align}
Let $\varepsilon>0$. By Chebyshev's inequality and \eqref{husimis}
$$
\mu_\psi(\{|p|>\varepsilon\})\le\frac1{\varepsilon^2}\int|p|^2\dd\mu_\psi
\le\frac{C_3(\hb+\eta)+\hb}{\varepsilon^2}.
$$
Now,
$$
\int F(q)\dd\mu_\psi=\int f(0,q)\dd\mu_\psi(p,q),
$$
 and
$$
|f(p,q)-f(0,q)|\le\mathsf m_f(\varepsilon),\qquad \text{if}\ |p|\le\varepsilon,
$$
while trivially
$$
|f(p,q)-f(0,q)|\le2\norm f_\infty.
$$
 Splitting the integral over
$\{|p|\le\varepsilon\}$ and $\{|p|>\varepsilon\}$ and using that $\mu_\psi$ is a
probability measure, we obtain
\begin{equation}\label{eq:step2}
\Big|\mu_\psi(f)-\int F(q)\dd\mu_\psi\Big|
\le\mathsf m_f(\varepsilon)+2\norm f_\infty\frac{C_3(\hb+\eta)+\hb}{\varepsilon^2}
=:e_1(\hb,\eta,\varepsilon).
\end{equation}

By Lemma \ref{lem:husimi} (ii),
$\int F(q)\dd\mu_\psi=\int(F*G_\hb)|\psi|^2\dd x$. We write
$$
\int(F*G_\hb)|\psi|^2-\int F|\chi|^2
=\int(F*G_\hb)\big(|\psi|^2-|\chi|^2\big)+\int\big(F*G_\hb-F\big)|\chi|^2 .
$$
Since $G_\hb$ is a probability density, $\norm{F*G_\hb}_\infty\le\norm F_\infty$.
Using $\big||\psi|^2-|\chi|^2\big|\le|\psi-\chi|(|\psi|+|\chi|)$, the
Cauchy--Schwarz inequality and $\norm\psi=\norm\chi=1$, the first term is
bounded by
$$
\norm F_\infty\int|\psi-\chi|(|\psi|+|\chi|)\dd x
\le\norm F_\infty\norm{\psi-\chi}\big(\norm\psi+\norm\chi\big)
=2\norm F_\infty\norm{\psi-\chi}\leq  2\norm F_\infty\sqrt{C_2\eta},
$$
where we have used the bound in \eqref{eq:step1}. Since
$\norm\chi=1$, the second term is bounded by $\norm{F*G_\hb-F}_\infty$. Hence
\begin{equation}\label{eq:step3}
\Big|\int F(q)\dd\mu_\psi-\int F|\chi|^2\Big|\le2\norm F_\infty\sqrt{C_2\eta}
+\norm{F*G_\hb-F}_\infty .
\end{equation}
Finally, since $\int G_\hb=1$ and $|F(x-y)-F(x)|\le\mathsf m_F(|y|)$,
\begin{equation}\label{eq:step33}
\norm{F*G_\hb-F}_\infty=\sup_x\Big|\int\big(F(x-y)-F(x)\big)G_\hb(y)\dd y\Big|
\le\int\mathsf m_F(|y|)G_\hb(y)\dd y=:e_2(\hb),
\end{equation}
and $e_2(\hb)\to0$ as $\hb\to0$, since $(G_\hb)_{\hb>0}$ is an approximate
identity with $\int|y|^2G_\hb=\hb$, and $F$ is uniformly continuous.

By \eqref{eq:chifact} with $g=F$, and
since $\int_0^\infty|R_0|^2r\dd r=1$,
$$
\int F|\chi|^2\dd x-\nu_c(f)=\int_0^\infty\Big(\int_0^{2\pi}\big(F(r\eph)-F(a\eph)\big)
\rho_c(\varphi)\dd\varphi\Big)|R_0(r)|^2r\dd r .
$$
Since $|r\eph-a\eph|=|r-a|$ and $\rho_c\dd\varphi$ is a probability measure,
the inner integral is bounded in absolute value by $\mathsf m_F(|r-a|)$, which is at most
$\mathsf m_F(\kappa)$ for $|r-a|\le\kappa$ and at most $2\norm F_\infty$
always. By Chebyshev's inequality and Lemma \ref{lem:energy}(ii),
$$
\int_{|r-a|>\kappa}|R_0(r)|^2r\dd r=\int_{||x|-a|>\kappa}|\psi^{(0)}_\hb|^2\dd x
\le\frac{1}{\kappa^2}\int(|x|-a)^2|\psi^{(0)}_\hb|^2\dd x
\le\frac{4\omega\hb}{\lambda a^2\kappa^2}.
$$
Hence, for every $\kappa>0$,
\begin{equation}\label{eq:step4}
\Big|\int F|\chi|^2\dd x-\nu_c(f)\Big|
\le\mathsf m_F(\kappa)+2\norm F_\infty\frac{4\omega\hb}{\lambda a^2\kappa^2}
=:e_3(\hb,\kappa).
\end{equation}

By \eqref{eq:step2}, \eqref{eq:step3}, \eqref{eq:step33} and \eqref{eq:step4} and the triangle
inequality, for all $\varepsilon,\kappa>0$,
$$
|\mu_\psi(f)-\nu_c(f)|\le e_1(\hb,\eta,\varepsilon)+2\norm F_\infty\sqrt{C_2\eta}
+e_2(\hb)+e_3(\hb,\kappa).
$$
Taking the infimum over $\varepsilon$ and $\kappa$ gives
$|\mu_\psi(f)-\nu_c(f)|\le\epsilon_f(\hb,\eta)$ with
$$
\epsilon_f(\hb,\eta):=\inf_{\varepsilon>0}e_1(\hb,\eta,\varepsilon)
+2\norm F_\infty\sqrt{C_2\eta}+e_2(\hb)+\inf_{\kappa>0}e_3(\hb,\kappa),
$$
which depends on $c$ only through $\eta$. Each term tends to $0$ as
$(\hb,\eta)\to(0,0)$. This is obvious for the middle terms. For the first, fix
$\varepsilon>0$, then
$\inf_{\varepsilon'}e_1(\hb,\eta,\varepsilon')\le e_1(\hb,\eta,\varepsilon)\to\mathsf m_f(\varepsilon)$,
so  that $\limsup_{(\hb,\eta)\to(0,0)}\inf_{\varepsilon'}e_1(\hb,\eta,\varepsilon')\le\mathsf m_f(\varepsilon)$,
which is arbitrarily small. Similarly,
$\limsup_{\hb\to0}\inf_{\kappa'}e_3(\hb,\kappa')\le\mathsf m_F(\kappa)$ for every $\kappa>0$.
This concludes the proof of the theorem.
\end{proof}

\section{Proofs of the main theorems}\label{sec:proofs}
In this final section we prove our three main results. To this end we need the following property of the Fej\'{e}r kernel. This is well  known but for sake of completeness a proof is given below.

\begin{lemma}\label{lem:fejer}
For every $\delta'\in(0,\pi]$ we have
$$K_N\ge0,\qquad \frac1{2\pi}\int_0^{2\pi}K_N\dd\varphi=1,\qquad \sup_{\delta'\le|\varphi|\le\pi}K_N(\varphi)\le
\big((2N+1)\sin^2(\delta'/2)\big)^{-1}.
$$
Consequently, as $N\to\infty$,
$$\frac1{2\pi}\int_0^{2\pi}g(\varphi)K_N(\varphi+\theta)\dd\varphi\to g(-\theta)$$
for every continuous $2\pi$-periodic $g$, uniformly in $\theta$.
\end{lemma}

\begin{proof}
The first two properties follow from  the very definition \eqref{eq:fejer} and Parseval, the third
from $|\sin((2N+1)\varphi/2)|\le1$ and the monotonicity of $\sin$ on
$[0,\pi/2]$. For the last claim, substitute $\varphi\mapsto\varphi-\theta$,
use periodicity, and split the integral into two parts according to an arbitrary, but fixed $\delta'\in(0,\pi]$, yielding
$$
\Big|\frac1{2\pi}\int_{-\pi}^{\pi}\big(g(\varphi-\theta)-g(-\theta)\big)K_N(\varphi)\dd\varphi\Big|
\le\mathsf m_g(\delta')+\frac{2\norm g_\infty}{(2N+1)\sin^2(\delta'/2)},
$$
where $\mathsf m_g$ is the modulus of continuity of $g$. Choosing first
$\delta'$ small and then $N$ large gives the claim, uniformly in $\theta$.
\end{proof}

\begin{proof}[Proof of Theorem \ref{thm:A}]
Write $\psi^N=\psi^{(N,\theta)}_\hb$ and $c^N=(c^N_n)_{n\in\Z}$ with
$c^N_n=(2N+1)^{-1/2}e^{in\theta}\mathbf 1_{|n|\le N}$.
Moreover, since the $\psi^{(n)}_\hb$ are orthonormal, $\norm{\psi^N}=1$. We now prove both statements separately.

(i) We must show that $\mu_{\psi^N}(f)\to 0$ for $f\in C_0(\mathbb{R}^4)$.
We first show that $\psi^N\rightharpoonup0$ weakly. To this avail, let $\xi\in\Hil$, $b_n=\ip{\xi}{\psi^{(n)}_\hb}$ and $M\in\N$. Splitting the sum at $|n|=M$, using $|b_n|\le\norm\xi$ for $|n|\le M$, and Cauchy--Schwarz and Bessel's inequality for $|n|>M$,
$$
|\ip{\xi}{\psi^N}|\le\frac{(2M+1)\norm\xi}{\sqrt{2N+1}}+\Big(\sum_{|n|>M}|b_n|^2\Big)^{1/2}.
$$
Letting first $N\to\infty$ and then $M\to\infty$ gives $\ip{\xi}{\psi^N}\to0$. 
Now let $f\in C_0(\mathbb{R}^4)$. Since $Q^B_\hb(f)$ is compact (see
Section \ref{sec:husimi}) and $\psi^N\rightharpoonup0$ weakly, we have
$\|Q^B_\hb(f)\psi^N\|\to0$. Hence, by \eqref{eq:husimi} and $\|\psi^N\|=1$,
$$
|\mu_{\psi^N}(f)|=|\langle\psi^N,Q^B_\hb(f)\psi^N\rangle|
\le\|Q^B_\hb(f)\psi^N\|\to0 .
$$

(ii) To prove that  $\int g|\psi_\hb^{(N,\theta)}|^2\to0$, we first claim the following  upper bound for $E_n$, 
\begin{align}\label{upperbounds}
E_n\le C_\hb(1+|n|^{4/3}),
\end{align}
 for some $C_\hb<\infty$ independent of $n$. To this end fix $\zeta\in C_c^\infty((-1,1))$,
$\zeta\ne0$, and put $r_n=2+|n|^{1/3}$ and
$\tau_n(x)=\zeta(r-r_n)e^{in\varphi}$. Since $\tau_n$ is smooth with support in
the annulus $\{r_n-1\le r\le r_n+1\}$, and $r_n-1\ge1$, we have
$\tau_n\in\mathcal D\cap\Hil_n\subset\Q\cap\Hil_n$. As $E_n$ is the lowest
eigenvalue of $h_\hb|_{\Hil_n}$, the variational principle gives
$E_n\le q_\hb(\tau_n)/\norm{\tau_n}^2$. By
\eqref{eq:gradpolar}, $|\nabla\tau_n|^2=|\zeta'(r-r_n)|^2+n^2r^{-2}|\zeta(r-r_n)|^2$,
so in polar coordinates
$$
\frac{q_\hb(\tau_n)}{\norm{\tau_n}^2}
=\frac{\frac{\hb^2}{2m}\int\big(|\zeta'(r-r_n)|^2+\frac{n^2}{r^2}|\zeta(r-r_n)|^2\big)r\dd r
+\int V(r)|\zeta(r-r_n)|^2r\dd r}{\int|\zeta(r-r_n)|^2r\dd r}.
$$
On the support we have $r_n-1\le r\le r_n+1$. Hence 
$$
\frac{\int|\zeta'(r-r_n)|^2r\dd r}{\int|\zeta(r-r_n)|^2r\dd r}
\le\frac{r_n+1}{r_n-1}\frac{\norm{\zeta'}^2}{\norm\zeta^2},\qquad
\frac{n^2}{r^2}\le\frac{n^2}{(r_n-1)^2},
$$
where the norms are in $L^2(\R)$.
Moreover,
$|r^2-a^2|\le r^2+a^2$ and $r\leq r_n+1$ give  $V(r)\le\frac\lambda4\big((r_n+1)^2+a^2\big)^2$, so we get
$$
E_n\le\frac{\hb^2}{2m}\Big(\frac{r_n+1}{r_n-1}\frac{\norm{\zeta'}^2}{\norm\zeta^2}
+\frac{n^2}{(r_n-1)^2}\Big)+\frac\lambda4\big((r_n+1)^2+a^2\big)^2 .
$$
Since 
$$\frac{r_n+1}{r_n-1}\le3,\qquad \frac{n^2}{(r_n-1)^2}=\frac{n^2}{(1+|n|^{1/3})^2}\le|n|^{4/3},\qquad \text{and}\
\big((r_n+1)^2+a^2\big)^2\le C(1+|n|^{4/3}),
$$
we obtain
$E_n\le C_\hb(1+|n|^{4/3})$, for some $C_\hb<\infty$ independent of $n$, proving \eqref{upperbounds} and therefore the claim.

Secondly, we show that for every fixed $\varrho>0$
\begin{align}\label{upperbounds2}
\int_{|x|\le\varrho}|\psi^N|^2\dd x \xrightarrow{N\to\infty}\ 0 .
\end{align}
Indeed, by Lemma \ref{lem:shift} and $q_\hb(S_n\psi^{(n)}_\hb)\ge0$,
\begin{align}\label{eq:escape at infinity}
E_n=q_\hb(\psi^{(n)}_\hb)\ge\frac{\hb^2n^2}{2m}\int\frac{|\psi^{(n)}_\hb|^2}{r^2}\dd x
\ge \frac{\hb^2n^2}{2m}\int_{|x|\le\varrho}\frac{|\psi_\hb^{(n)}|^2}{r^2}dx\ge\frac{\hb^2n^2}{2m\varrho^2}\int_{|x|\le\varrho}|\psi^{(n)}_\hb|^2\dd x ,
\end{align}
since $r^{-2}\ge\varrho^{-2}$ on $\{|x|\le\varrho\}$. Combining with the upper
bound \eqref{upperbounds} and using that $1+|n|^{4/3}\le2|n|^{4/3}$ for $n\ne0$, we get, with
$C'_\hb:=4mC_\hb/\hb^2$,
$$
p_n(\varrho):=\int_{|x|\le\varrho}|\psi^{(n)}_\hb|^2\dd x\le\frac{2m\varrho^2}{\hb^2n^2}E_n
\le C'_\hb\varrho^2|n|^{-2/3}\qquad(n\ne0).
$$
Now,
$|\psi^N|^2=\frac1{2N+1}\sum_{|n|,|m|\le N}e^{i(n-m)\theta}\psi^{(n)}_\hb\overline{\psi^{(m)}_\hb}$,
and $\psi^{(n)}_\hb\overline{\psi^{(m)}_\hb}$ is a radial function times
$e^{i(n-m)\varphi}$. Since the disc $\{|x|\le\varrho\}$ is rotation invariant
and $\int_0^{2\pi}e^{i(n-m)\varphi}\dd\varphi=0$ for $n\ne m$, the cross terms
vanish. Using $p_0(\varrho)\le1$ and
$\sum_{1\le|n|\le N}|n|^{-2/3}\le2\int_0^Nt^{-2/3}\dd t=6N^{1/3}$,
$$
\int_{|x|\le\varrho}|\psi^N|^2\dd x=\frac1{2N+1}\sum_{|n|\le N}p_n(\varrho)
\le\frac{1+6C'_\hb\varrho^2N^{1/3}}{2N+1}\ \xrightarrow{N\to\infty}\ 0,
$$
proving the second claim.

Using these two intermediate results, we are in a position to prove the statement (ii). Let hereto $g\in C_0(\R^2)$ and  take $\varrho>0$ arbitrary. Since $\norm{\psi^N}=1$,
$$
\Big|\int g|\psi^N|^2\dd x\Big|\le\sup_{|x|>\varrho}|g|
+\norm g_\infty\int_{|x|\le\varrho}|\psi^N|^2\dd x .
$$
Letting $N\to\infty$ and exploiting \eqref{upperbounds2} gives
$\limsup_N|\int g|\psi^N|^2|\le\sup_{|x|>\varrho}|g|$, which tends to $0$ as
$\varrho\to\infty$ because $g\in C_0$. Hence $\int g|\psi^N|^2\to0$.
\end{proof}

\begin{proof}[Proof of Theorem \ref{thm:B}]
(i) Let $f\in C_0(\R^4)$, let $c=c^N$ be as in the proof of Theorem \ref{thm:A},
and assume the phase convention fixed by \eqref{eq:phase}.
Since $|c_n|^2=(2N+1)^{-1}$ for $|n|\le N$ and
$\sum_{|n|\le N}n^2=\frac{N(N+1)(2N+1)}3$,
$$
\eta_\hb(c)=\frac{\hb}{2N+1}\sum_{|n|\le N}(1+n^2)=\hb\Big(1+\frac{N(N+1)}{3}\Big)\to0
$$
as $\hb\to0$ with $N$ fixed. Moreover
$$\Theta_c(\varphi)=(2N+1)^{-1/2}\sum_{|n|\le N}e^{in(\varphi+\theta)}
=(2N+1)^{-1/2}D_N(\varphi+\theta).$$
By the very definition of $\rho_c$ and \eqref{eq:fejer}, it therefore follows that
$\rho_c(\varphi)=K_N(\varphi+\theta)/2\pi$, so that
$$
\nu_c(f)=\int_0^{2\pi}f(0,a\eph)\rho_c(\varphi)\dd\varphi
=\frac1{2\pi}\int_0^{2\pi}f(0,a\eph)K_N(\varphi+\theta)\dd\varphi
=\mu^{(N,\theta)}_0(f).
$$
Since $\psi_{\hb,c}=\psi^{(N,\theta)}_\hb$, Theorem \ref{thm:key} gives
$$
\big|\mu_{\psi^{(N,\theta)}_\hb}(f)-\mu^{(N,\theta)}_0(f)\big|
=\big|\mu_{\psi_{\hb,c}}(f)-\nu_c(f)\big|
\le\epsilon_f\big(\hb,\eta_\hb(c)\big),
$$
and the right-hand side tends to $0$, because
$(\hb,\eta_\hb(c))\to(0,0)$ as  $\hb\to0$.

(ii) By definition,
$\mu^{(N,\theta)}_0(f)=\frac1{2\pi}\int_0^{2\pi}g(\varphi)K_N(\varphi+\theta)\dd\varphi$
with $\varphi\mapsto g(\varphi)=f(0,a\eph)$, which is continuous and $2\pi$-periodic.
Lemma \ref{lem:fejer} gives
$\mu_0^{(N,\theta)}(f)\to g(-\theta)=f(0,ae_{-\theta})=\delta_{z_\theta}(f)$.
\end{proof}

\begin{proof}[Proof of Theorem \ref{thm:C}]
Assume the phase convention Eq. \eqref{eq:phase}, and write $c_n=e^{in\theta}w_n$
with $w\in\ell^2(\Z)$ and $\norm w_{\ell^2}=1$. Note that
$\eta_\hb(c)=\hb\sum_n(1+n^2)|w_n|^2$, so the first condition in
\eqref{eq:jointcond} says $\eta_\hb(c)\to0$. In particular
$\eta_\hb(c)<\infty$ for small $\hb$.

Let $f\in C_0(\R^4)$ and $\psi=\psi_{\hb,c}$. By the triangle
inequality and Theorem \ref{thm:key},
$$
\big|\mu_\psi(f)-f(0,ae_{-\theta})\big|
\le\epsilon_f\big(\hb,\eta_\hb(c)\big)+\big|\nu_c(f)-f(0,ae_{-\theta})\big| .
$$
The first term tends to $0$, since $(\hb,\eta_\hb(c))\to(0,0)$. Moreover
$\nu_c(f)=\int_0^{2\pi}g\rho_c\dd\varphi$ with $g(\varphi)=f(0,a\eph)$, which is
continuous on the circle $\mathbb T$, and $f(0,ae_{-\theta})=g(-\theta)$.
Hence it suffices to show that $\rho_c\dd\varphi\to\delta_{-\theta}$ weakly,
i.e.
\begin{align}\label{eqs:weak}
\int_0^{2\pi}g\rho_c\dd\varphi\to g(-\theta),
\end{align}
for every $g\in C(\mathbb T).$

Since $\eta_\hb(c)<\infty$, the Cauchy--Schwarz
inequality gives
$$
|\Theta_c(\varphi)|\leq\sum_n|c_n|\le\big(\sum_n(1+n^2)^{-1}\big)^{1/2}\big(\sum_n(1+n^2)|c_n|^2\big)^{1/2}<\infty,
$$
so $\Theta_c=\sum_nc_ne^{in\varphi}$ converges absolutely (and uniformly in $\varphi$), and
$$
\rho_c(\varphi)=\frac{|\Theta_c(\varphi)|^2}{2\pi}
=\frac1{2\pi}\sum_{n,m}c_n\overline{c_m}e^{i(n-m)\varphi},
$$
with an absolutely convergent double series, uniformly in $\varphi$. Integrating term by term against
$e^{-ik\varphi}$, $k\in\Z$, and using
$\frac1{2\pi}\int_0^{2\pi}e^{i(n-m-k)\varphi}\dd\varphi=\delta_{n,m+k}$, we get
$$
\int_0^{2\pi}\rho_c(\varphi)e^{-ik\varphi}\dd\varphi=\sum_mc_{m+k}\overline{c_m}
=e^{ik\theta}\sum_mw_{m+k}\overline{w_m} ,
$$
since $c_{m+k}\overline{c_m}=e^{i(m+k)\theta}w_{m+k}e^{-im\theta}\overline{w_m}
=e^{ik\theta}w_{m+k}\overline{w_m}$. With $(\tau_kw)_m=w_{m+k}$ the sum equals
$\ip{w}{\tau_kw}_{\ell^2}$. Since $\norm w=1$, we have
$1-\ip{w}{\tau_kw}=\ip{w}{w-\tau_kw}$, and therefore, by the Cauchy--Schwarz inequality,
$$
\Big|\int_0^{2\pi}\rho_c(\varphi)e^{-ik\varphi}\dd\varphi-e^{ik\theta}\Big|
=\big|\ip{w}{\tau_kw}-1\big|\le\norm{\tau_kw-w}_{\ell^2}.
$$
Now, for $k\ge1$ we have the telescoping
identity $\tau_kw-w=\sum_{j=0}^{k-1}\tau_j(\tau_1w-w)$, and each summand has
norm $\norm{\tau_1w-w}$, since $\tau_j$ is unitary on $\ell^2(\Z)$. By the triangle inequality,
$\norm{\tau_kw-w}\le k\norm{\tau_1w-w}$. For $k<0$ the same argument with
$\tau_{-1}$, together with $\norm{\tau_{-1}w-w}=\norm{w-\tau_1w}$, gives
$\norm{\tau_kw-w}\le|k|\norm{\tau_1w-w}$. For $k=0$, both sides are trivially zero.
Since
$$
\norm{\tau_1w-w}^2=\sum_n|w_{n+1}-w_n|^2\to 0
$$
by the second condition in \eqref{eq:jointcond}, it follows that for every fixed $k\in\Z$,
$$
\int_0^{2\pi}\rho_c(\varphi)e^{-ik\varphi}\dd\varphi\ \longrightarrow\ e^{ik\theta}
=\int e^{-ik\varphi}\dd\delta_{-\theta}(\varphi).
$$
Thus every Fourier coefficient of $\rho_c\dd\varphi$ converges to the
corresponding coefficient of $\delta_{-\theta}$.

If
$P(\varphi)=\sum_{|k|\le K}a_ke^{ik\varphi}$ is a trigonometric polynomial, then by linearity, applying the
above convergencewith $-k$ in place of $k$,
$$
\int_0^{2\pi}P\rho_c\dd\varphi=\sum_{|k|\le K}a_k\int_0^{2\pi}\rho_ce^{ik\varphi}\dd\varphi
\ \longrightarrow\ \sum_{|k|\le K}a_ke^{-ik\theta}=P(-\theta).
$$

Finally, let $g\in C(\mathbb T)$ and $\varepsilon>0$. Since $K_N$ is a
trigonometric polynomial,
$Q_N(x):=\frac1{2\pi}\int_0^{2\pi}g(\varphi)K_N(\varphi-x)\dd\varphi$ is a
trigonometric polynomial in $x$, and by Lemma \ref{lem:fejer} (whose
convergence is uniform in $\theta$) $\norm{Q_N-g}_\infty\to0$. Choose $N$ large such that $P=Q_N$ satisfies
$\norm{g-P}_\infty\le\varepsilon$. Since $\rho_c\dd\varphi$ and $\delta_{-\theta}$
are probability measures,
\begin{align*}
\Big|\int g\rho_c\dd\varphi-g(-\theta)\Big|
&\le\int|g-P|\rho_c\dd\varphi+\Big|\int P\rho_c\dd\varphi-P(-\theta)\Big|+|P(-\theta)-g(-\theta)|
\\&\le2\varepsilon+\Big|\int P\rho_c\dd\varphi-P(-\theta)\Big|.
\end{align*}
Now apply the previous step. In summary, 
$$\limsup_{\hb\to 0}\big|\int g\rho_c\dd\varphi-g(-\theta)\big|\le2\varepsilon$$ for
every $\varepsilon>0$, that is $\int g\rho_c\dd\varphi\to g(-\theta)$. This proves \eqref{eqs:weak} and
therefore the first statement of the theorem.
\\\\
\noindent
If we take $w=(2N+1)^{-1/2}\mathbf 1_{[-N,N]}$, then $\psi_\hb=\psi^{(N,\theta)}_\hb$.
We have $(\tau_1w)_n=(2N+1)^{-1/2}\mathbf 1_{[-N-1,N-1]}(n)$, so $\tau_1w-w$ is
nonzero only at $n=-N-1$ and $n=N$, where it equals $\pm(2N+1)^{-1/2}$. Hence
$$
\sum_n|w_{n+1}-w_n|^2=\norm{\tau_1w-w}^2=2/(2N+1).
$$
Moreover, since $\sum_{|n|\le N}n^2=\frac{N(N+1)(2N+1)}3$, it holds
$$
\hb\sum_n(1+n^2)|w_n|^2=\frac{\hb}{2N+1}\sum_{|n|\le N}(1+n^2)=\hb\Big(1+\frac{N(N+1)}3\Big).
$$
Both tend to $0$ if $N=N_\hb\to\infty$ and $\hb N_\hb^2\to0$ as $\hb\to0$, so
\eqref{eq:jointcond} holds and the first part gives
$\mu_{\psi^{(N_\hb,\theta)}_\hb}\to\delta_{z_\theta}$.
\end{proof}

This paper is concluded with the following remarks.

\begin{remark}\label{rem:phases}
The phase convention \eqref{eq:phase} is essential for Theorem \ref{thm:B}
and Theorem \ref{thm:C}. Other choices of phases, i.e. replacing
$\psi^{(n)}_\hb$ by $e^{i\alpha_n}\psi^{(n)}_\hb$ with $\alpha_n\in\R$, may change
$\rho_c$, and the limit may then be a Dirac measure at a different point of the
circle, or become a mixture of several. The latter follows by taking e.g.\
$\theta=0$ and $\alpha_n=\frac\pi2$ for odd $n$, $\alpha_n=0$ for even $n$,
which yields
$\lim_N\lim_\hb\mu_{\psi^{(N,0)}_\hb}=\frac12\big(\delta_{(0,ae_0)}+\delta_{(0,-ae_0)}\big)$.

This convention is the analogue of Tasaki's choice in \cite{Tasaki2019}, where
the trial states $\Gamma^M_L$ of the tower are positive multiples of
$(\hat O^{\pm}_L)^{|M|}\Phi^{\rm gs}_L$ for $\pm M\ge0$. In this work, $\psi^{(n)}_\hb$ is
required to have nonnegative overlap with $e^{in\varphi}\psi^{(0)}_\hb$, the
counterpart of $(\hat O^{\pm}_L)^{|n|}\Phi^{\rm gs}_L$. This fixes the phase so that, by
Lemma \ref{lem:overlap}, $\psi^{(n)}_\hb$ is close to $e^{in\varphi}\psi^{(0)}_\hb$
itself in $L^2$ if $\hb n^2$ is small.
\hfill$\diamond$
\end{remark}

\begin{remark}
It may be clear that the eigenvectors of $h_\hbar$ are not known in closed
form. The proofs use only the variational characterisation of $E_n$,
orthogonality of the sectors, an explicit trial function and the
harmonic-oscillator comparison \eqref{eq:harmcomp}--\eqref{eq:oscbound} for the
gap, and the identity \eqref{eq:shift}. As a result, it is expected that
Theorems  \ref{thm:B} and \ref{thm:C} extend to any continuous radial
potential $V\ge 0$ that grows at least quadratically at infinity, with a unique
nondegenerate minimum circle $\{r=a\}$ with $a>0$, i.e. $V(a)=0$ and $V$ is
$C^2$ near $a$ with $V''(a)>0$, and $\inf\{V(r):|r-a|\ge\kappa\}>0$ for every
$\kappa>0$. In that case \eqref{eq:harmcomp} may be replaced, for fixed small
$\varepsilon>0$, by the Taylor bounds
$(1-\varepsilon)\frac{V''(a)}2s^2\le V(a+s)\le(1+\varepsilon)\frac{V''(a)}2s^2$,
valid for $|s|$ sufficiently small (depending on $\varepsilon$).
\hfill$\diamond$
\end{remark}

\begin{remark}\label{rem:doublewell}
The method also applies, with standard modifications, to the double well
$-\frac{\hb^2}{2m}\frac{d^2}{dx^2}+\frac\lambda4(x^2-a^2)^2$ on $L^2(\R)$, with
$\Z_2$ in place of $SO(2)$ and $\operatorname{sgn}(x)$ in place of $e^{in\varphi}$.
The role of $S_n$ is played by $\psi\mapsto\operatorname{sgn}(x)\psi$ on odd
functions: since an odd $\psi$ in the form domain satisfies $\psi(0)=0$, the
function $\operatorname{sgn}(x)\psi$ is even, lies again in the form domain, and
has the same form value. If $\psi_{\hb,\rm e},\psi_{\hb,\rm o}$ are the even and odd ground states with
$\ip{\operatorname{sgn}(x)\psi_{\hb,\rm e}}{\psi_{\hb,\rm o}}\ge0$, one obtains
$$
\mu_{(\psi_{\hb,\rm e}\pm\psi_{\hb,\rm o})/\sqrt2}\longrightarrow\delta_{(0,\pm a)}\qquad(\hb\to0).
$$
Thus, for this finite symmetry group, no second limit $N\to\infty$ is needed.
\hfill$\diamond$
\end{remark}

\paragraph{Acknowledgments.}
C.J.F. van de Ven is supported by a  Marie Sk\l odowska-Curie Actions (MSCA) Fellowship for postdoctoral research, under project number 101210672--MACROQC and acknowledges the support of the European Commission. He thanks Klaas Landsman for the fruitful discussions and comments on SSB.
\\\\
\noindent
\paragraph{Data availability statement.} 
Data sharing is not applicable to this article as no new data were created or analysed in this study.

\end{document}